\documentclass[aps,prb,reprint,superscriptaddress,amsmath,amssymb,floatfix]{revtex4-2}

\usepackage{graphicx}
\usepackage{bm}
\usepackage{tikz}
\usetikzlibrary{arrows.meta}
\usepackage[colorlinks=true,linkcolor=blue,citecolor=blue,urlcolor=blue]{hyperref}

\begin{document}

\title{Real-Frequency Covariance Approach to Dynamical Correlation Functions}

\author{Jianwei Gong}
\affiliation{School of Physics, Peking University, Beijing 100871, China}

\author{Dingping Li}
\email{lidp@pku.edu.cn}
\affiliation{School of Physics, Peking University, Beijing 100871, China}

\date{\today}

\begin{abstract}
We extend the covariance method for computing two-particle correlation functions directly to real frequency on the closed two-branch Keldysh contour.
This formulation avoids the ill-posed problem of numerical analytic continuation from imaginary frequencies.
It therefore enables direct calculation of experimentally relevant observables, such as spectral functions, spin excitations, optical conductivity, and dc transport, to interpret experiments.
We test the method on the half-filled paramagnetic two-dimensional Hubbard model within the self-consistent spin-GW approximation and benchmark it against independent Matsubara calculations.
A real-frequency post-GW update develops a shallow antinodal pseudogap-like dip while the node remains metallic.
Furthermore, we prove analytically and verify numerically that the real-frequency covariance framework preserves both $U(1)$ charge and $\mathrm{SU}(2)$ spin Ward--Takahashi identities, providing a solid foundation for the validity of the approach.
\end{abstract}

\maketitle

\section{Introduction}
\label{sec:introduction}

Nonperturbative many-body methods play a central role in condensed
matter physics, especially for strongly correlated systems where
perturbation theory fails. To compare theory directly with experiments,
one must compute real-frequency dynamical observables. Key examples
include the single-particle spectral function measured by
angle-resolved photoemission
spectroscopy~\cite{Damascelli2003,Sobota2021}, dynamical spin
excitations probed by inelastic neutron scattering~\cite{Coldea2001} and
resonant inelastic x-ray scattering~\cite{Ament2011,LeTacon2011},
optical conductivity~\cite{Basov2005,Basov2011}, and dc
resistivity~\cite{Hussey2004,Phillips2022}. Computing both
single-particle spectra and two-body response functions within a
consistent framework is essential for understanding correlated phenomena
such as pseudogap formation, strong spin fluctuations, and bad-metal
transport~\cite{Keimer2015,Brown2019,Schafer2021}.

Imaginary-time and Matsubara-frequency formulations are widely used in
finite-temperature many-body physics. Because imaginary-axis correlation
functions are smooth and free of real-frequency poles, imaginary-axis
solvers are standard in quantum Monte Carlo~\cite{Hirsch1985,Gull2011},
dynamical mean-field theory~\cite{Georges1996}, and diagrammatic
methods~\cite{Rohringer2018}. Retarded functions are analytic in the
upper half of the complex frequency plane, so real-frequency spectra are
often extracted afterward by numerical analytic continuation. Common
approaches include maximum entropy~\cite{Jarrell1996}, stochastic
sampling~\cite{Shao2023}, Pad\'e approximants~\cite{Vidberg1977},
Nevanlinna interpolation~\cite{Fei2021}, and minimal pole
representations~\cite{Zhang2024}. Although these methods have improved
greatly, the numerical inversion remains ill-posed. Small statistical or
systematic errors on the imaginary axis can cause large uncertainties on
the real axis, so the achievable resolution depends on both the input
accuracy and the continuation scheme~\cite{Goulko2017}. Even
deterministic Matsubara solvers without sampling noise remain sensitive
to finite precision, frequency cutoffs, and solver residuals, requiring
careful continuation strategies, such as in GW~\cite{Duchemin2020}. As a result, narrow quasiparticle
peaks and shallow pseudogap features can be hard to resolve. For
bosonic responses, imaginary-axis data constrain the low-frequency
integrated weight better than the detailed line shape. Sharp
low-frequency spin peaks and the dc transport limit are therefore hard
to recover reliably~\cite{Schott2016Boson,Gunnarsson2010}.

To obtain dynamical spectra without numerical analytic continuation,
several real-time and real-frequency methods have been developed on the
Keldysh contour~\cite{Keldysh1965,KadanoffBaym1962,Stefanucci2013}.
Time-domain methods solve the Kadanoff--Baym equations, including
nonequilibrium dynamical mean-field theory~\cite{Aoki2014} and real-time
GW~\cite{Kwong2000,Stan2009,Schlunzen2020}, or evaluate real-time
diagrams with Inchworm quantum Monte Carlo~\cite{Cohen2015} and tensor
cross interpolation~\cite{NunezFernandez2022}. However, resolving sharp
low-energy features requires long time propagation. Directly on the
real-frequency axis, Keldysh functional renormalization
group~\cite{Jakobs2010a,Jakobs2010b}, multipoint spectral
representations~\cite{Kugler2021}, and real-frequency parquet
methods~\cite{Ge2024} have been developed mainly for quantum impurity
models, with quantics tensor-train compression reducing multi-frequency
storage~\cite{Shinaoka2023,Ritter2024}. Symbolic algorithmic Matsubara
integration has also computed perturbative real-frequency spin
susceptibilities on the two-dimensional Hubbard
lattice~\cite{Taheridehkordi2019,Taheridehkordi2020}, while
real-frequency or pole-based self-consistent GW has been explored in
one-dimensional lattice models~\cite{Honet2022,Quinzi2025}. Still,
conserving momentum- and frequency-resolved two-body lattice responses
remain rare. To ensure $U(1)$ charge and $\mathrm{SU}(2)$ spin
conservation, together with derived sum rules such as the longitudinal
$f$-sum rule, an approximation must preserve the full Ward--Takahashi
identities (WTIs)~\cite{BaymKadanoff1961,Baym1962,Krien2017}. On the
real-frequency axis, direct WTI tests have so far focused on the $U(1)$
charge identity in impurity models~\cite{Ritz2025}.

Recently, a nonperturbative covariant many-body framework based on
modified and generalized GW (GGW) approximations has been developed on
the imaginary-frequency axis. Starting from a modified GW (HGW)
truncation and its covariant charge correlator~\cite{Sun2021}, this
approach was generalized to a full covariant linear-response theory
within GGW that simultaneously preserves the WTI and the
fluctuation--dissipation theorem (FDT)~\cite{Li2023}. Subsequent applications demonstrated this framework across correlated
Hubbard systems. In the three-dimensional attractive Hubbard model, it
captures superconducting fluctuations across the weak-to-intermediate
BCS--BEC crossover and massless Goldstone modes~\cite{Xiong2025}. In the two-dimensional repulsive Hubbard model, the post-GW scheme
produces a pseudogap at low temperature in the particle--hole-symmetric
half-filled state~\cite{Li2026}, $\mathrm{SU}(2)$ symmetrization
restores continuous spin-rotation and lattice translational
symmetries~\cite{Xiao2026}, and calculations for cuprate Hubbard models
obtain $d$-wave superconducting transition temperatures comparable to
experiments~\cite{Gong2026}. However, all of these covariant and post-GW
calculations have so far been performed on the imaginary-frequency axis,
so direct comparison with real-frequency spectral and transport
observables still requires numerical analytic continuation.

In this work, we extend the GGW+covariance theory from the
imaginary-frequency axis to the real-frequency axis using the closed
two-branch Keldysh contour in thermal equilibrium. Starting from a
converged real-frequency GGW background, we derive the
real-frequency covariance equations for the three-point vertices and
two-body response functions. The formalism retains the full Hartree,
Maki--Thompson (MT)~\cite{Maki1968,Thompson1970}, and Aslamazov--Larkin
(AL)~\cite{Aslamazov1968} feedback terms and avoids numerical analytic
continuation entirely. To check numerical accuracy without an ill-posed
inversion, we project our real-frequency one-body and two-body spectra
onto the Matsubara axis via exact spectral representations and benchmark
them against independent imaginary-time calculations. We apply this
framework to the half-filled two-dimensional Hubbard model within
spin-GW+covariance. We demonstrate accurate real-to-imaginary agreement,
verify both Abelian $U(1)$ charge and non-Abelian $\mathrm{SU}(2)$ spin
WTIs directly on the real-frequency axis, and show that a real-frequency
post-GW update~\cite{Li2026} captures the spin-fluctuation-driven
antinodal pseudogap.

The remainder of this paper is organized as follows.
Section~\ref{sec:methods} presents the two-branch Keldysh formulation of
equilibrium real-frequency GGW and derives the real-frequency covariance
equations. Section~\ref{sec:results}
benchmarks the real-frequency spin-GW, covariance, and post-GW results
against independent Matsubara calculations, analyzes the real-frequency
spin excitations and post-GW spectral evolution in the two-dimensional
Hubbard model, and tests the real-frequency $U(1)$ charge and
$\mathrm{SU}(2)$ spin WTIs across different vertex truncations.
Section~\ref{sec:conclusion} summarizes our conclusions and outlook. Detailed
derivations, WTI proofs, and real-frequency antiferromagnetic benchmarks
are given in the Appendices.

\section{Methods}
\label{sec:methods}

\subsection{Real-time contour}
\label{subsec:contour}

\begin{figure}[htbp]
  \centering
  \definecolor{keldyshBlue}{HTML}{1F5AA6}
\definecolor{keldyshRed}{HTML}{B8292F}
\definecolor{keldyshTeal}{HTML}{1B9E77}
\definecolor{axisGray}{HTML}{7A7A7A}
\definecolor{guideGray}{HTML}{A6A6A6}
\begin{tikzpicture}[
  x=1.05cm, y=1.0cm,
  axis/.style={draw=axisGray, line width=0.55pt, -{Stealth[length=1.65mm,width=1.15mm]}},
  guide/.style={draw=guideGray, line width=0.5pt, densely dashed},
  cplus/.style={draw=keldyshBlue, line width=1.15pt, line cap=round, line join=round},
  cminus/.style={draw=keldyshRed, line width=1.15pt, line cap=round, line join=round},
  cmats/.style={draw=keldyshTeal, line width=1.15pt, line cap=round, line join=round},
  arr/.style={-{Stealth[length=2.1mm,width=1.55mm]}},
  every node/.style={font=\small, inner sep=1.5pt}
]
  \node[anchor=west] at (0.00, 0.96) {\textbf{(a)}\enspace Closed real-time contour $C$};

  \draw[axis] (0.78, 0.00) -- (7.75, 0.00);
  \draw[axis] (3.95, -0.58) -- (3.95, 0.66);
  \node[anchor=north east, font=\footnotesize, text=axisGray] at (7.75, -0.06) {$\mathrm{Re}\,z$};
  \node[anchor=west, font=\footnotesize, text=axisGray] at (4.03, 0.61) {$\mathrm{Im}\,z$};

  \draw[cplus, densely dashed] (0.88, 0.20) -- (1.38, 0.20);
  \draw[cminus, densely dashed] (1.38, -0.20) -- (0.88, -0.20);

  \draw[cplus] (1.38, 0.20) -- (6.58, 0.20) arc[start angle=90, end angle=0, radius=0.20];
  \draw[cplus, arr] (2.42, 0.20) -- (2.84, 0.20);
  \draw[cplus, arr] (5.12, 0.20) -- (5.54, 0.20);

  \draw[cminus] (6.78, 0.00) arc[start angle=0, end angle=-90, radius=0.20] -- (1.38, -0.20);
  \draw[cminus, arr] (5.54, -0.20) -- (5.12, -0.20);
  \draw[cminus, arr] (2.84, -0.20) -- (2.42, -0.20);

  \node[anchor=south, text=keldyshBlue] at (5.33, 0.27) {$C_+$};
  \node[anchor=north, text=keldyshRed] at (5.33, -0.27) {$C_-$};
  \node[anchor=east] at (0.76, 0.00) {$-\infty$};
  \node[anchor=south west] at (6.76, 0.14) {$+\infty$};

  \begin{scope}[yshift=-2.15cm]
    \node[anchor=west] at (0.00, 0.96) {\textbf{(b)}\enspace Konstantinov--Perel' contour};

    \draw[axis] (0.78, 0.00) -- (7.75, 0.00);
    \draw[axis] (3.95, -1.62) -- (3.95, 0.66);
    \node[anchor=north east, font=\footnotesize, text=axisGray] at (7.75, -0.06) {$\mathrm{Re}\,z$};
    \node[anchor=west, font=\footnotesize, text=axisGray] at (4.03, 0.61) {$\mathrm{Im}\,z$};

    \draw[guide] (1.55, 0.20) -- (1.55, -0.28);
    \draw[guide] (1.62, -1.32) -- (3.95, -1.32);
    \draw[draw=axisGray, line width=0.55pt] (3.89, -1.32) -- (4.01, -1.32);
    \node[anchor=west, font=\footnotesize, text=axisGray] at (4.04, -1.32) {$-i\beta$};

    \draw[cplus] (1.55, 0.20) -- (6.58, 0.20) arc[start angle=90, end angle=0, radius=0.20];
    \draw[cplus, arr] (2.56, 0.20) -- (2.98, 0.20);
    \draw[cplus, arr] (5.12, 0.20) -- (5.54, 0.20);
    \fill[keldyshBlue] (1.55, 0.20) circle[radius=1.65pt];

    \draw[cminus] (6.78, 0.00) arc[start angle=0, end angle=-90, radius=0.20]
      -- (1.69, -0.20) arc[start angle=90, end angle=135, radius=0.14];
    \draw[cminus, arr] (5.54, -0.20) -- (5.12, -0.20);
    \draw[cminus, arr] (2.98, -0.20) -- (2.56, -0.20);

    \fill[black!75] (6.78, 0.00) circle[radius=1.35pt];

    \draw[cmats] ({1.69-0.14*cos(45)}, {-0.34+0.14*sin(45)})
      arc[start angle=135, end angle=180, radius=0.14] -- (1.55, -1.32);
    \draw[cmats, arr] (1.55, -0.64) -- (1.55, -1.04);
    \fill[keldyshTeal] (1.55, -1.32) circle[radius=1.65pt];

    \node[anchor=south, text=keldyshBlue] at (5.33, 0.27) {$C_+$};
    \node[anchor=north, text=keldyshRed] at (5.33, -0.27) {$C_-$};
    \node[anchor=west, text=keldyshTeal] at (1.66, -0.84) {$C_{\mathrm M}$};
    \node[anchor=east] at (1.43, 0.22) {$t_0$};
    \node[anchor=south west] at (6.78, 0.14) {$t_f$};
    \node[anchor=north] at (1.55, -1.42) {$t_0 - i\beta$};
  \end{scope}
\end{tikzpicture}
  \caption{Time contours for thermal equilibrium. (a) Closed real-time
  contour $C=C_+\cup C_-$ used in this work, going from $-\infty$ to
  $+\infty$ along $C_+$ and back along $C_-$. (b) Konstantinov--Perel'
  contour with finite endpoints, where the imaginary-time branch
  $C_{\mathrm M}$ runs from $t_0$ to $t_0-i\beta$.}
  \label{fig:time-contours}
\end{figure}
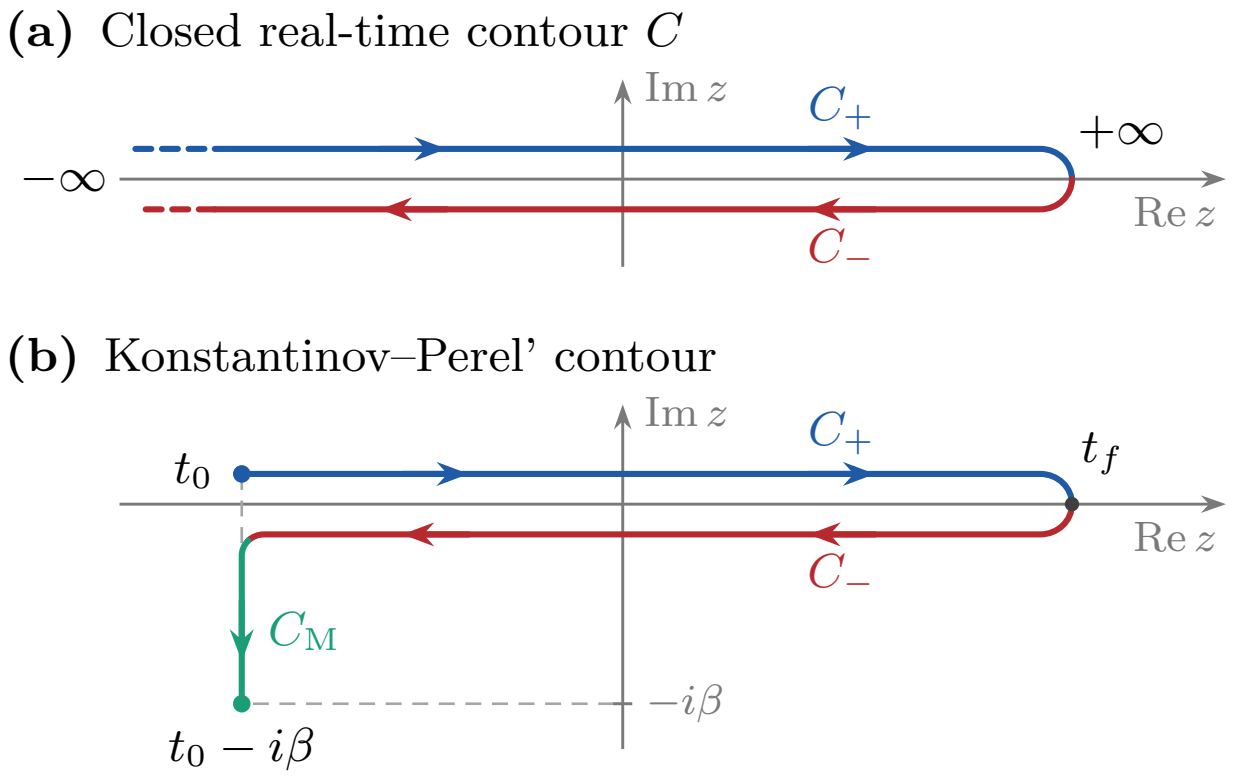

The closed-time-path formalism provides a unified framework for
equilibrium and nonequilibrium many-body
systems~\cite{Schwinger1961,Keldysh1965,Chou1985}. Our derivation uses
the closed real-time Keldysh contour $C=C_+\cup C_-$ shown in
Fig.~\ref{fig:time-contours}(a), which runs forward along $C_+$ from
$-\infty$ to $+\infty$ and returns backward along $C_-$ from $+\infty$
to $-\infty$. For
comparison, Fig.~\ref{fig:time-contours}(b) shows the
Konstantinov--Perel' contour~\cite{Konstantinov1961} at finite endpoints $t_0,t_f$ with an
imaginary-time branch $C_{\mathrm M}$ ending at $t_0-i\beta$, where
$\beta$ is the inverse temperature (in units with $\hbar=k_{\mathrm B}=1$).
In thermal equilibrium, sending $t_0\to-\infty$ and $t_f\to+\infty$
decouples $C_{\mathrm M}$ from real-time correlators; thermal occupation
then enters solely through the Kubo--Martin--Schwinger (KMS) boundary
condition~\cite{Kubo1957,Martin1959,KadanoffBaym1962,Stefanucci2013} on
the real-frequency axis, avoiding numerical analytic continuation.

\subsection{GGW on the Keldysh contour}
\label{subsec:real-frequency-ggw}

Let $1=(\mathbf r_1,z_1)$ with contour time $z_1\in C=C_+\cup C_-$ and
$\int_C d1=\sum_{\mathbf r_1}\int_C dz_1$. With Grassmann fields
$\psi_\alpha^*$ and $\psi_\alpha$
($\alpha,\alpha'\in\{\uparrow,\downarrow\}$), we define
\begin{align}
 G_{\alpha\alpha'}(1,2)&=i\langle\psi_{\alpha'}^*(2)\psi_\alpha(1)\rangle_C,
 \notag\\
 \rho^a(1)&=\sum_{\alpha,\alpha'}
 \psi_\alpha^*(1)\sigma^a_{\alpha\alpha'}\psi_{\alpha'}(1),
 \label{eq:contour-green}
\end{align}
where $\langle\cdots\rangle_C$ is the contour average,
$a,b\in\{0,x,y,z\}$, $\sigma^0$ is the identity matrix, and
$\sigma^{x,y,z}$ are the Pauli matrices. The interaction action is
\begin{equation}
 S_{\mathrm{int}}=-\frac12\sum_{a,b}\int_C d1\,d2\,
 \rho^a(1)V^{ab}(1,2)\rho^b(2),
 \label{eq:ggw-channel-interaction}
\end{equation}
with a local interaction $V^{ab}(1,2)=v_a\delta_{ab}\delta_C(1,2)$
normal-ordered at equal contour times. Denoting contour convolution by
$(A\circ B)(1,2)=\int_C d3\,A(1,3)B(3,2)$ with matrix multiplication
over spin or channel indices, the GGW
approximation~\cite{Hedin1965,Li2023} replaces the full internal interaction vertices in the
contour Dyson--Schwinger equations by the bare matrices $\sigma^a$:
\begin{align}
 G^{-1}(1,2)&=G_0^{-1}(1,2)-\Sigma(1,2),\notag\\
 W^{ab}(1,2)&=V^{ab}(1,2)\notag\\
 &+\sum_{a',b'}\!\int_C\! d3\,d4\,
   V^{aa'}(1,3)P^{a'b'}(3,4)W^{b'b}(4,2),
 \label{eq:ggw-contour-dyson}
\end{align}
\begin{align}
 P^{ab}(1,2)&=-i\operatorname{tr}_s\!\left[
 \sigma^a G(1,2)\sigma^b G(2,1)\right],\notag\\
 \Sigma_{\mathrm c}(1,2)&=i\sum_{a,b}
 \sigma^a G(1,2)\sigma^b W_{\mathrm c}^{ab}(1,2).
 \label{eq:ggw-contour-skeleton}
\end{align}
Here $G_0$ is the free thermal propagator, inverses are taken under
$\circ$, and $W_{\mathrm c}=W-V$. The full self-energy is
$\Sigma(1,2)=\delta_C(1,2)[\Sigma_{\mathrm H}(1)+
\Sigma_{\mathrm F}(1)]+\Sigma_{\mathrm c}(1,2)$, where
\begin{align}
 \Sigma_{\mathrm H}(1)&=\sum_a v_a\sigma^a
 \operatorname{tr}_s[\sigma^a n(1)],\notag\\
 \Sigma_{\mathrm F}(1)&=-\sum_a v_a\sigma^a n(1)\sigma^a,\qquad
 n(1)=-iG(1,1^+),
 \label{eq:ggw-static}
\end{align}
and $1^+$ is infinitesimally later than $1$ along $C$.

\subsection{Two-branch matrix form and equilibrium GGW}
\label{subsec:two-branch}

For any two-point kernel $M$, let $M^{\kappa\lambda}$ denote its value with the
first time on $C_\kappa$ and the second on $C_\lambda$ ($\kappa,\lambda\in\{+,-\}$)~\cite{Rammer1986,Kamenev2009,Stefanucci2013}. Its
branch matrix and branch metric are
\begin{equation}
 \mathbf M=\begin{pmatrix}M^{++}&M^{+-}\\M^{-+}&M^{--}\end{pmatrix},
 \qquad S=\begin{pmatrix}s_+&0\\0&s_-\end{pmatrix},
 \label{eq:keldysh-branch-matrix}
\end{equation}
with diagonal entries $s_\pm=\pm 1$, where each entry of $\mathbf M$
retains its spin, site, or channel indices. Under identical
evolution on $C_+$ and $C_-$, contour ordering implies
$M^{++}+M^{--}=M^{+-}+M^{-+}$ both in and out of equilibrium. Rewriting
$\int_C dz\,F(z)=\int_{-\infty}^{+\infty}dt\,[F(t_+)-F(t_-)]$ maps
contour convolution to
$(\mathbf A\circ\mathbf B)(1,2)=\int d3\,\mathbf A(1,3)S\mathbf B(3,2)$
(with real-time coordinates $1,2,3$ and
$\int d3=\sum_{\mathbf r_3}\int_{\mathbb R}dt_3$) and the contour unit
kernel to $\delta_C^{\kappa\lambda}(1,2)=S_{\kappa\lambda}\delta(1-2)=s_\kappa\delta_{\kappa\lambda}\delta(1-2)$.

In a translationally invariant state, decompose $\mathbf r=(\mathbf R,i)$
into Bravais lattice vector $\mathbf R$ and intracell site $i$, so that
$M_{ij}^{\kappa\lambda}(1,2)=M_{ij}^{\kappa\lambda}(\mathbf R_1-\mathbf R_2,t_1-t_2)$. With $k=(\mathbf k,\omega)$, $q=(\mathbf q,\nu)$, $N_c$ unit cells, and
$\int_k=N_c^{-1}\sum_{\mathbf k}\int\frac{d\omega}{2\pi}$ (and
similarly $\int_q$), we use the Fourier convention
$M_{ij}^{\kappa\lambda}(\mathbf R,t)=\int_k e^{i\mathbf k\cdot\mathbf R-i\omega t}
M_{ij}^{\kappa\lambda}(k)$. In momentum--frequency space,
Eq.~\eqref{eq:ggw-contour-dyson} becomes
\begin{align}
 \mathbf G(k)&=\mathbf G_0(k)
 +\mathbf G_0(k)S\boldsymbol\Sigma(k)S\mathbf G(k),\notag\\
 \mathbf W(q)&=\mathbf V(q)
 +\mathbf V(q)S\mathbf P(q)S\mathbf W(q),
 \label{eq:ggw-frequency-branch-closure}
\end{align}
with matrix multiplication over branch, intracell, and spin (or
channel) indices, while Eq.~\eqref{eq:ggw-contour-skeleton} reads
\begin{align}
 P_{ij}^{\kappa\lambda,ab}(q)
 &=-i\int_k\operatorname{tr}_s\!\left[
 \sigma^a G_{ij}^{\kappa\lambda}(k+q)\sigma^b G_{ji}^{\lambda\kappa}(k)\right],\notag\\
 \Sigma_{\mathrm c,ij}^{\kappa\lambda}(k)
 &=i\sum_{a,b}\int_q\sigma^a G_{ij}^{\kappa\lambda}(k-q)\sigma^b
 W_{\mathrm c,ij}^{\kappa\lambda,ab}(q),
 \label{eq:ggw-frequency-branch-skeleton}
\end{align}
while with $v_{ij}^{ab}=\delta_{ij}v_a\delta_{ab}$, the instantaneous
kernels are
\begin{align}
 V_{ij}^{\kappa\lambda,ab}(q)&=S_{\kappa\lambda}v_{ij}^{ab},\notag\\
 \Sigma_{ij}^{\kappa\lambda}(k)&=\Sigma_{\mathrm c,ij}^{\kappa\lambda}(k)
 +S_{\kappa\lambda}\delta_{ij}(\Sigma_{\mathrm H,i}+\Sigma_{\mathrm F,i}),
 \label{eq:ggw-frequency-branch-static}
\end{align}
with Eq.~\eqref{eq:ggw-static} evaluated using
$n_i=-i\int_k G_{ii}^{+-}(k)$.

In terms of the retarded and advanced kernels $M^{R/A}$
(Appendix~\ref{app:keldysh}), the diagonal entries and spectral
function satisfy
\begin{align}
 M^{++}&=M^R+M^{+-},&
 M^{--}&=M^{+-}-M^A,\notag\\
 A_M&=i(M^R-M^A).
 \label{eq:ggw-branch-spectral}
\end{align}
In thermal equilibrium, the contour KMS relations
(Appendix~\ref{app:keldysh}),
$X^{-+}(k)=-e^{\beta\omega}X^{+-}(k)$ for
$X\in\{G_0,G,\Sigma,\Sigma_{\mathrm c}\}$ and
$Y^{-+}(q)=e^{\beta\nu}Y^{+-}(q)$ for $Y\in\{P,W,W_{\mathrm c}\}$,
combine with Eq.~\eqref{eq:ggw-branch-spectral} to give
\begin{align}
 X^{+-}(k)&=if_\beta(\omega)A_X(k),\notag\\
 X^{-+}(k)&=-i[1-f_\beta(\omega)]A_X(k),\notag\\
 Y^{+-}(q)&=-in_B(\nu)A_Y(q),\notag\\
 Y^{-+}(q)&=-i[1+n_B(\nu)]A_Y(q),
 \label{eq:ggw-thermal-components}
\end{align}
where $f_\beta(\omega)=(e^{\beta\omega}+1)^{-1}$ and
$n_B(\nu)=(e^{\beta\nu}-1)^{-1}$. Applying the Langreth
rules~\cite{Stefanucci2013,Ness2011} to
Eq.~\eqref{eq:ggw-frequency-branch-skeleton} directly yields the
retarded and advanced polarization and correlation self-energy:
\begin{align}
 P_{ij}^{R/A,ab}(q)
 &=-i\int_k\operatorname{tr}_s\!\Bigl[
   \sigma^a G_{ij}^{R/A}(k+q)\sigma^b G_{ji}^{+-}(k)\notag\\
 &\quad{}+\sigma^a G_{ij}^{+-}(k+q)\sigma^b G_{ji}^{A/R}(k)\Bigr],\notag\\
 \Sigma_{\mathrm c,ij}^{R/A}(k)
 &=i\sum_{a,b}\int_q\Bigl[
   \sigma^a G_{ij}^{R/A}(k-q)\sigma^b W_{\mathrm c,ij}^{-+,ab}(q)\notag\\
 &\quad{}+\sigma^a G_{ij}^{+-}(k-q)\sigma^b W_{\mathrm c,ij}^{R/A,ab}(q)\Bigr].
 \label{eq:ggw-langreth-ra}
\end{align}
The free propagator input is
\begin{equation}
 G_0^{R/A}(k)=
 [(\omega\pm i\eta)\mathbf 1-h_0(\mathbf k)+\mu\mathbf 1]^{-1},
 \qquad \eta\to0^+,
 \label{eq:ggw-free-input}
\end{equation}
where $h_0(\mathbf k)$ is the free Hamiltonian and $\mu$ is the
chemical potential.

As derived via the Keldysh rotation in Appendix~\ref{app:keldysh},
Eq.~\eqref{eq:ggw-frequency-branch-closure} decouples into
$G^{R/A}=[(G_0^{R/A})^{-1}-\Sigma^{R/A}]^{-1}$,
$W^{R/A}=v+vP^{R/A}W^{R/A}$, and exact off-diagonal equations whose
screening block is $W^{\pm\mp}(q)=W^R(q)P^{\pm\mp}(q)W^A(q)$. Because
the GGW cycle $G\to P\to W\to\Sigma\to G$ is self-consistently
compatible with Eq.~\eqref{eq:ggw-thermal-components} even at finite
$\eta>0$, the equilibrium iteration closes directly on the
real-frequency axis. However, a finite numerical broadening $\eta$ in
Eq.~\eqref{eq:ggw-free-input} acts as an artificial damping rate
$2\eta$ (Appendix~\ref{app:keldysh}) and must be distinguished from
the causal limit $\eta\to 0^+$ in conservation-law checks.

\subsection{Covariance on the real-frequency axis}
\label{subsec:covariant-ggw}

To obtain the conserving linear response within
GGW~\cite{BaymKadanoff1961,Li2023}, we add a one-body
probe perturbation $-\mathcal J_\phi$ to the Hamiltonian, so that
$G_{0,\phi}^{-1}=G_0^{-1}+\mathcal J_\phi$, keeping the branch sources
$\phi_\ell^+$ and $\phi_\ell^-$ independent, where $\ell$ labels the
probe component. For any two-point kernel $M$, taking functional
derivatives with respect to $\phi$ defines the three-point vertex
functions
\begin{align}
 \Lambda_{M,\ell}^{\kappa\lambda;\zeta}(1,2;3)
 &=\left.\frac{\delta M_\phi^{\kappa\lambda}(1,2)}
                {\delta\phi_\ell^\zeta(3)}\right|_{\phi=0},
 \notag\\
 \Gamma_{M,\ell}^{\kappa\lambda;\zeta}(1,2;3)
 &=\left.\frac{\delta (M_\phi^{-1})^{\kappa\lambda}(1,2)}
                {\delta\phi_\ell^\zeta(3)}\right|_{\phi=0},
 \label{eq:covariant-vertex-definitions}
\end{align}
where $\kappa,\lambda,\zeta\in\{+,-\}$ label the two endpoints and the source branch,
and inverses are taken under the operation $\circ$ specified below. Taking functional derivatives of
$M_\phi\circ M_\phi^{-1}=\delta_C$ gives
$\Lambda_{M,\ell}=-M\circ\Gamma_{M,\ell}\circ M$, and taking
functional derivatives of Eq.~\eqref{eq:ggw-contour-dyson}
(Appendix~\ref{app:covariant}) yields
\begin{align}
 \Gamma_{G,\ell}
 &=\gamma_\ell-\Gamma_{\mathrm H,\ell}
   -\Gamma_{\mathrm{MT},\ell}-\Gamma_{\mathrm{AL},\ell},\notag\\
 \Lambda_{W,\ell}&=W\circ\Lambda_{P,\ell}\circ W,
 \label{eq:covariant-dyson-vertices}
\end{align}
where $\gamma_\ell^{\kappa\lambda;\zeta}=\delta\mathcal J_\phi^{\kappa\lambda}/\delta\phi_\ell^\zeta$
is the bare vertex, and $\Gamma_{\mathrm H,\ell}$,
$\Gamma_{\mathrm{MT},\ell}$, and $\Gamma_{\mathrm{AL},\ell}$ denote the
Hartree, MT, and AL
contributions to $\delta\Sigma_\phi/\delta\phi_\ell$,
respectively~\cite{Strinati1988,Kontani2008}.

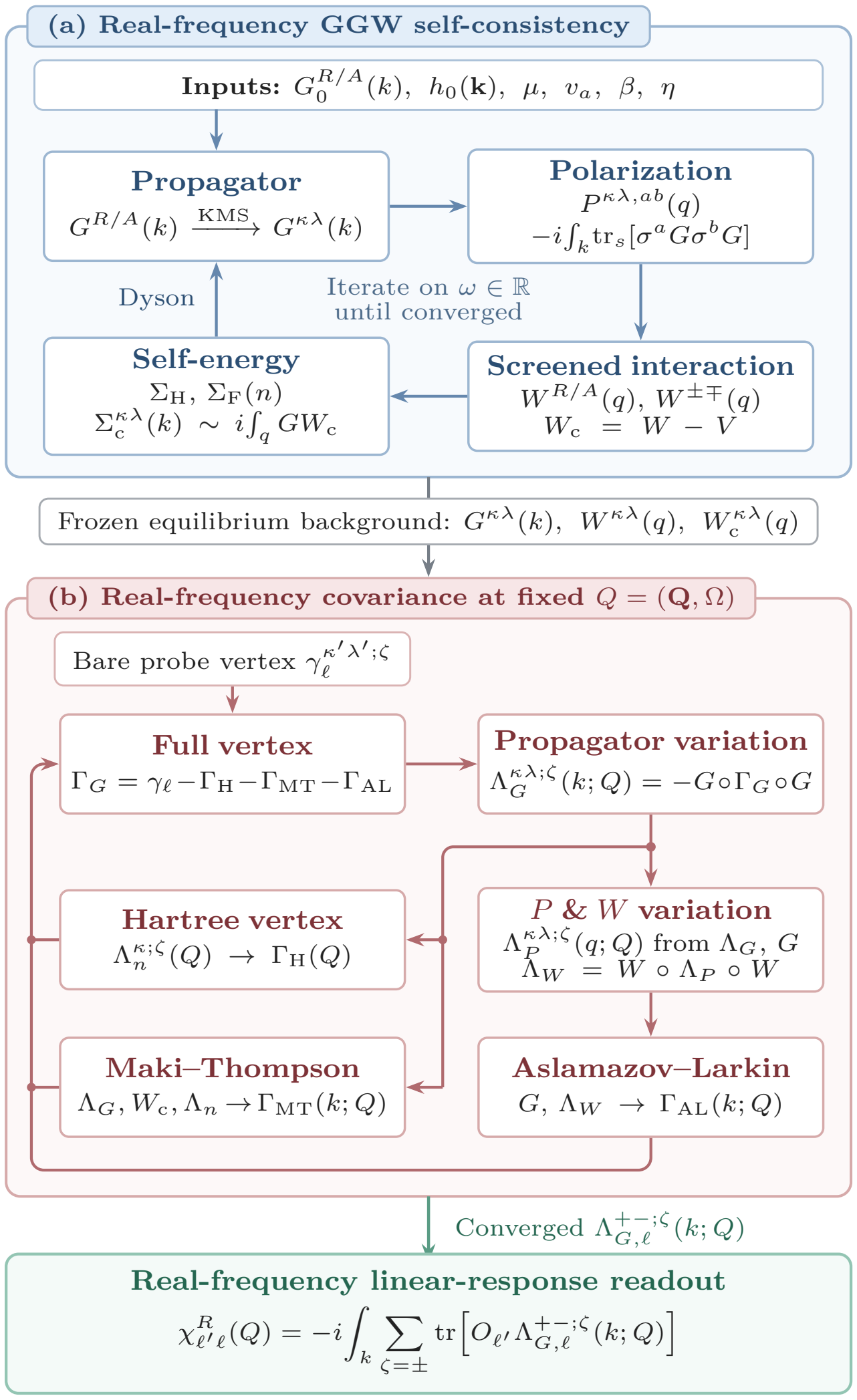
\begin{figure}[tbp]
  \centering
\definecolor{wfBlueBg}{HTML}{F7FAFD}
\definecolor{wfBluePillBg}{HTML}{E3EEF9}
\definecolor{wfBlueBorder}{HTML}{9CB6D1}
\definecolor{wfBlueStroke}{HTML}{6587AD}
\definecolor{wfBlueText}{HTML}{2B4E73}

\definecolor{wfRedBg}{HTML}{FDF8F8}
\definecolor{wfRedPillBg}{HTML}{F7E6E7}
\definecolor{wfRedBorder}{HTML}{D6AAAA}
\definecolor{wfRedStroke}{HTML}{B06A6E}
\definecolor{wfRedText}{HTML}{7D3237}

\definecolor{wfTealBg}{HTML}{F4FAF8}
\definecolor{wfTealBorder}{HTML}{93C5B3}
\definecolor{wfTealStroke}{HTML}{5A9C85}
\definecolor{wfTealText}{HTML}{246650}

\definecolor{wfInk}{HTML}{222222}
\definecolor{wfGray}{HTML}{767E87}
\begin{tikzpicture}[
  x=1.0cm, y=1.0cm,
  >=Stealth,
  every node/.style={font=\scriptsize, text=wfInk},
  stagebox/.style={rounded corners=4pt, line width=0.75pt},
  pill/.style={rounded corners=2.5pt, line width=0.6pt,
               inner xsep=5.5pt, inner ysep=2.2pt, font=\scriptsize\bfseries},
  subpill/.style={rounded corners=2.5pt, line width=0.55pt, fill=white,
                  align=center, inner xsep=5pt, inner ysep=2.2pt},
  nodeblue/.style={draw=wfBlueBorder, fill=white, rounded corners=2.5pt,
                   line width=0.65pt, align=center, text width=3.20cm,
                   minimum height=1.08cm, inner xsep=3pt, inner ysep=3pt},
  nodered/.style={draw=wfRedBorder, fill=white, rounded corners=2.5pt,
                  line width=0.65pt, align=center, text width=3.20cm,
                  minimum height=0.98cm, inner xsep=3pt, inner ysep=3pt},
  outbox/.style={draw=wfTealBorder, fill=wfTealBg, rounded corners=3.5pt,
                 line width=0.8pt, align=center, minimum width=8.36cm,
                 inner xsep=5pt, inner ysep=4.5pt},
  arrblue/.style={draw=wfBlueStroke, line width=0.8pt, -{Stealth[length=1.8mm,width=1.3mm]}},
  arrred/.style={draw=wfRedStroke, line width=0.8pt, -{Stealth[length=1.8mm,width=1.3mm]}},
  arrteal/.style={draw=wfTealStroke, line width=0.85pt, -{Stealth[length=1.9mm,width=1.35mm]}},
  arrgray/.style={draw=wfGray, line width=0.8pt, -{Stealth[length=1.8mm,width=1.3mm]}}
]
  \filldraw[stagebox, draw=wfBlueBorder, fill=wfBlueBg]
    (0.00, 0.00) rectangle (8.36, -4.46);
  \node[pill, draw=wfBlueBorder, fill=wfBluePillBg, text=wfBlueText, anchor=west]
    at (0.20, 0.00) {(a) Real-frequency GGW self-consistency};

  \node[subpill, draw=wfBlueBorder!85, minimum width=7.80cm] (inp) at (4.18, -0.58)
    {\textbf{Inputs:}\enspace $G_0^{R/A}(k)$,\; $h_0(\mathbf k)$,\; $\mu$,\; $v_a$,\; $\beta$,\; $\eta$};

  \node[nodeblue] (G) at (2.08, -1.78) {%
    {\footnotesize\bfseries\color{wfBlueText}Propagator}\\[1.5pt]
    $G^{R/A}(k)\xrightarrow{\text{KMS}} G^{\kappa\lambda}(k)$};

  \node[nodeblue] (P) at (6.28, -1.78) {%
    {\footnotesize\bfseries\color{wfBlueText}Polarization}\\[1pt]
    $P^{\kappa\lambda,ab}(q)$\\[-0.5pt]
    $-i\!\int_k\!\operatorname{tr}_s[\sigma^a G\sigma^b G]$};

  \node[nodeblue] (W) at (6.28, -3.66) {%
    {\footnotesize\bfseries\color{wfBlueText}Screened interaction}\\[1pt]
    $W^{R/A}(q),\,W^{\pm\mp}(q)$\\[-0.5pt]
    $W_{\mathrm c}=W-V$};

  \node[nodeblue] (Sig) at (2.08, -3.66) {%
    {\footnotesize\bfseries\color{wfBlueText}Self-energy}\\[1pt]
    $\Sigma_{\mathrm H},\,\Sigma_{\mathrm F}(n)$\\[-0.5pt]
    $\Sigma_{\mathrm c}^{\kappa\lambda}(k)\sim i\!\int_q G W_{\mathrm c}$};

  \draw[arrblue] (2.08, -0.82) -- (G.north);

  \draw[arrblue] (G.east) -- (P.west);
  \draw[arrblue] (P.south) -- (W.north);
  \draw[arrblue] (W.west) -- (Sig.east);
  \draw[arrblue] (Sig.north) -- (G.south)
    node[midway, left=2.5pt, font=\scriptsize, text=wfBlueText, align=right] {Dyson};

  \node[font=\scriptsize, text=wfBlueText!85, align=center] at (4.18, -2.72)
    {Iterate on $\omega\in\mathbb R$\\[-1pt]until converged};

  \draw[arrgray] (4.18, -4.46) -- (4.18, -5.45);
  \node[subpill, draw=wfGray!65] at (4.18, -4.90)
    {Frozen equilibrium background:\enspace $G^{\kappa\lambda}(k)$,\; $W^{\kappa\lambda}(q)$,\; $W_{\mathrm c}^{\kappa\lambda}(q)$};

  \filldraw[stagebox, draw=wfRedBorder, fill=wfRedBg]
    (0.00, -5.66) rectangle (8.36, -11.58);
  \node[pill, draw=wfRedBorder, fill=wfRedPillBg, text=wfRedText, anchor=west]
    at (0.20, -5.66) {(b) Real-frequency covariance at fixed $Q=(\mathbf Q,\Omega)$};

  \node[subpill, draw=wfRedBorder!90] (gam0) at (2.24, -6.26)
    {Bare probe vertex $\gamma_\ell^{\kappa'\lambda';\zeta}$};

  \node[nodered] (GamG) at (2.24, -7.30) {%
    {\footnotesize\bfseries\color{wfRedText}Full vertex}\\[1.5pt]
    $\Gamma_G=\gamma_\ell-\Gamma_{\mathrm H}-\Gamma_{\mathrm{MT}}-\Gamma_{\mathrm{AL}}$};

  \node[nodered] (LamG) at (6.38, -7.30) {%
    {\footnotesize\bfseries\color{wfRedText}Propagator variation}\\[1.5pt]
    $\Lambda_G^{\kappa\lambda;\zeta}(k;Q)=-G\circ\Gamma_G\circ G$};

  \node[nodered] (GamH) at (2.24, -9.04) {%
    {\footnotesize\bfseries\color{wfRedText}Hartree vertex}\\[1.5pt]
    $\Lambda_n^{\kappa;\zeta}(Q)\to\Gamma_{\mathrm H}(Q)$};

  \node[nodered] (LamW) at (6.38, -9.04) {%
    {\footnotesize\bfseries\color{wfRedText}$P$ \& $W$ variation}\\[1pt]
    $\Lambda_P^{\kappa\lambda;\zeta}(q;Q)$ from $\Lambda_G,\,G$\\[-0.5pt]
    $\Lambda_W = W\circ\Lambda_P\circ W$};

  \node[nodered] (GamMT) at (2.24, -10.50) {%
    {\footnotesize\bfseries\color{wfRedText}Maki--Thompson}\\[1.5pt]
    $\Lambda_G,W_{\mathrm c},\Lambda_n\!\to\!\Gamma_{\mathrm{MT}}(k;Q)$};

  \node[nodered] (GamAL) at (6.38, -10.50) {%
    {\footnotesize\bfseries\color{wfRedText}Aslamazov--Larkin}\\[1.5pt]
    $G,\,\Lambda_W\to\Gamma_{\mathrm{AL}}(k;Q)$};

  \draw[arrred] (gam0.south) -- (GamG.north);
  \draw[arrred] (GamG.east) -- (LamG.west);

  \draw[arrred] (LamG.south) -- (LamW.north);
  \draw[draw=wfRedStroke, line width=0.8pt, rounded corners=3pt]
    (6.38, -8.12) -- (4.32, -8.12) -- (4.32, -10.50);
  \fill[wfRedStroke] (6.38, -8.12) circle[radius=1.35pt];
  \draw[arrred] (4.32, -9.04) -- (GamH.east);
  \draw[arrred] (4.32, -10.50) -- (GamMT.east);
  \fill[wfRedStroke] (4.32, -9.04) circle[radius=1.25pt];

  \draw[arrred] (LamW.south) -- (GamAL.north);

  \draw[arrred, rounded corners=3.5pt]
    (GamAL.south) -- (6.38, -11.32) -- (0.25, -11.32) -- (0.25, -7.30) -- (GamG.west);
  \draw[draw=wfRedStroke, line width=0.8pt] (GamMT.west) -- (0.25, -10.50);
  \draw[draw=wfRedStroke, line width=0.8pt] (GamH.west) -- (0.25, -9.04);
  \fill[wfRedStroke] (0.25, -10.50) circle[radius=1.25pt];
  \fill[wfRedStroke] (0.25, -9.04) circle[radius=1.25pt];

  \draw[arrteal] (4.18, -11.58) -- (4.18, -12.24)
    node[midway, right=4pt, font=\scriptsize, text=wfTealText]
    {Converged $\Lambda_{G,\ell}^{+-;\zeta}(k;Q)$};

  \node[outbox] (out) at (4.18, -12.84) {%
    {\footnotesize\bfseries\color{wfTealText}Real-frequency linear-response readout}\\[2pt]
    $\displaystyle\chi_{\ell'\ell}^R(Q)
     = -i\!\int_k\sum_{\zeta=\pm}\operatorname{tr}\!\left[O_{\ell'}\Lambda_{G,\ell}^{+-;\zeta}(k;Q)\right]$};
\end{tikzpicture}
  \caption{Two-stage real-frequency GGW+covariance workflow. (a)
  Equilibrium GGW self-consistent loop on the real-frequency axis
  [Eqs.~\eqref{eq:ggw-frequency-branch-closure}--\eqref{eq:ggw-free-input}],
  closing $G\to P\to W\to\Sigma\to G$ through the KMS relations. (b)
  Covariance equations
  [Eqs.~\eqref{eq:covariant-frequency-dyson}--\eqref{eq:covariant-frequency-self-energy}]
  solved at each fixed external transfer $Q=(\mathbf Q,\Omega)$ on the
  converged equilibrium background $\{G^{\kappa\lambda},W^{\kappa\lambda},W_{\mathrm c}^{\kappa\lambda}\}$.
  The loop includes Hartree, MT, and AL
  vertex terms and outputs the retarded response $\chi_{\ell'\ell}^R(Q)$
  via Eq.~\eqref{eq:covariant-frequency-response}.}
  \label{fig:workflow}
\end{figure}

In a translationally invariant equilibrium system, we define the
two-leg Fourier transform
\begin{equation}
 \Lambda_{M,ij}^{\kappa\lambda;\zeta}(1,2;3)
 =\int_{k,Q}e^{ik\cdot(x_1-x_2)+iQ\cdot(x_1-x_3)}
  \Lambda_{M,ij}^{\kappa\lambda;\zeta}(k;Q),
 \label{eq:covariant-two-leg-fourier}
\end{equation}
with $Q=(\mathbf Q,\Omega)$, $x=(\mathbf R,t)$, and
$k\cdot x=\mathbf k\cdot\mathbf R-\omega t$, and the same convention
for $\Gamma_M$.

Omitting the probe index $\ell$ below, Fourier transforming
$\Lambda_G=-G\circ\Gamma_G\circ G$ and
$\Lambda_W=W\circ\Lambda_P\circ W$ yields
(Appendix~\ref{app:covariant})
\begin{align}
 \Lambda_G^{\kappa\lambda;\zeta}(k;Q)
 &=-\sum_{\kappa',\lambda'=\pm}s_{\kappa'} s_{\lambda'}\,
   G^{\kappa\kappa'}(k+Q)\notag\\
 &\quad{}\times\Gamma_G^{\kappa'\lambda';\zeta}(k;Q)\,G^{\lambda'\lambda}(k),
 \notag\\
 \Lambda_W^{\kappa\lambda;\zeta}(q;Q)
 &=\sum_{\kappa',\lambda'=\pm}s_{\kappa'} s_{\lambda'}\,
   W^{\kappa\kappa'}(q+Q)\notag\\
 &\quad{}\times\Lambda_P^{\kappa'\lambda';\zeta}(q;Q)\,W^{\lambda'\lambda}(q),
 \label{eq:covariant-frequency-dyson}
\end{align}
with matrix multiplication over intracell and spin (or channel)
indices. Taking functional derivatives of
Eqs.~\eqref{eq:ggw-contour-skeleton} and \eqref{eq:ggw-static} and
Fourier transforming yields (Appendix~\ref{app:covariant})
\begin{align}
 \Lambda_{P,ij}^{\kappa\lambda;\zeta,ab}(q;Q)
 &=-i\int_k\operatorname{tr}_s\!\Big[
 \sigma^a\Lambda_{G,ij}^{\kappa\lambda;\zeta}(k+q;Q)\sigma^b G_{ji}^{\lambda\kappa}(k)
 \notag\\
 &\quad{}+\sigma^a G_{ij}^{\kappa\lambda}(k+q+Q)\sigma^b
 \Lambda_{G,ji}^{\lambda\kappa;\zeta}(k;Q)\Big].
 \label{eq:covariant-frequency-bubble}
\end{align}
The Hartree vertex is
\begin{align}
 \Gamma_{\mathrm H,ij}^{\kappa\lambda;\zeta}(Q)
 &=S_{\kappa\lambda}\delta_{ij}\sum_a v_a\sigma^a
   \operatorname{tr}_s\!\left[\sigma^a\Lambda_{n,ii}^{\kappa;\zeta}(Q)\right],
 \notag\\
 \Lambda_{n,ii}^{\kappa;\zeta}(Q)
 &=-i\int_k e^{i s_\kappa\omega 0^+}\Lambda_{G,ii}^{\kappa\kappa;\zeta}(k;Q),
 \label{eq:covariant-frequency-static}
\end{align}
where $e^{i s_\kappa\omega 0^+}$ implements the contour limit
$t_1^+=t_1+s_\kappa 0^+$. Using $\Lambda_{W_{\mathrm c}}=\Lambda_W$ (since
$V$ is source independent), the MT and AL
vertices read
\begin{align}
 \Gamma_{\mathrm{MT},ij}^{\kappa\lambda;\zeta}(k;Q)
 &=-S_{\kappa\lambda}\delta_{ij}\sum_a v_a\sigma^a
   \Lambda_{n,ii}^{\kappa;\zeta}(Q)\sigma^a\notag\\
 &\quad{}+i\sum_{a,b}\int_q
 \sigma^a\Lambda_{G,ij}^{\kappa\lambda;\zeta}(k-q;Q)\sigma^b
 W_{\mathrm c,ij}^{\kappa\lambda,ab}(q),\notag\\
 \Gamma_{\mathrm{AL},ij}^{\kappa\lambda;\zeta}(k;Q)
 &=i\sum_{a,b}\int_q
 \sigma^a G_{ij}^{\kappa\lambda}(k-q)\sigma^b
 \Lambda_{W,ij}^{\kappa\lambda;\zeta,ab}(q;Q).
 \label{eq:covariant-frequency-self-energy}
\end{align}
Equations~\eqref{eq:covariant-frequency-dyson}--\eqref{eq:covariant-frequency-self-energy}
decouple for different external momenta and frequencies
$Q=(\mathbf Q,\Omega)$, so the linear system can be solved
independently at each fixed $Q$.

For a physical probe $\phi_\ell^+=\phi_\ell^-=\phi_\ell$, the response
is the sum over $\zeta$. For a local, source-independent observable
$\hat O_{\ell'}(1)=c^\dagger(1)O_{\ell'}c(1)$, the retarded
susceptibility $\chi^R_{\ell'\ell}(1,3)=
\delta\langle\hat O_{\ell'}(1)\rangle_\phi/\delta\phi_\ell(3)|_{\phi=0}
=i\theta(t_1-t_3)\langle[\hat O_{\ell'}(1),\hat O_\ell(3)]\rangle$
per unit cell is read out from the lesser variation as
\begin{equation}
 \chi_{\ell'\ell}^R(Q)
 =-i\int_k\sum_{\zeta=\pm}
 \operatorname{tr}\!\left[
 O_{\ell'}\Lambda_{G,\ell}^{+-;\zeta}(k;Q)\right],
 \label{eq:covariant-frequency-response}
\end{equation}
where $\operatorname{tr}$ contracts both spin and intracell indices. If
$\hat O_{\ell'}$ depends explicitly on $\phi$ (as for the diamagnetic
current under Peierls coupling), $\langle\delta\hat O_{\ell'}/\delta\phi_\ell\rangle$
adds a contact term to Eq.~\eqref{eq:covariant-frequency-response}.

Finally, for $\zeta=\pm$,
Eqs.~\eqref{eq:covariant-frequency-dyson}--\eqref{eq:covariant-frequency-self-energy}
differ only in $\gamma_\ell^{\kappa'\lambda';\zeta}$. Computing
$\chi_{\ell'\ell}^R$ alone therefore requires solving only one system
driven by the physical bare vertex
$\gamma_\ell^{\kappa'\lambda'}=\sum_{\zeta=\pm}\gamma_\ell^{\kappa'\lambda';\zeta}$
(Appendix~\ref{app:covariant}). Keeping $\zeta=\pm$ separate also gives the
contour components $\chi^{\pm\mp}$.
Figure~\ref{fig:workflow} summarizes the complete two-stage
real-frequency workflow, from the equilibrium GGW self-consistent cycle
to the linearized covariance system and response readout.

\section{Results}
\label{sec:results}

\newcommand{\panelrow}[4]{%
 \begin{tikzpicture}
  \node[anchor=south west,inner sep=0] (img) at (0,0)
   {\includegraphics[width=#1]{#2}};
  \begin{scope}[x={(img.south east)},y={(img.north west)}]
   \node[anchor=north west,font=\small\bfseries,inner sep=0pt]
    at (0.000,1.012) {#3};
   \node[anchor=north west,font=\small\bfseries,inner sep=0pt]
    at (0.502,1.012) {#4};
  \end{scope}
 \end{tikzpicture}%
}

\subsection{Real-frequency spin-GW and covariance in the paramagnetic state}
\label{subsec:para-benchmarks}

To benchmark the real-frequency formulation, we consider the
two-dimensional square-lattice Hubbard model with nearest-neighbor
hopping $t=1$ (used as the energy unit throughout), next-nearest-neighbor
hopping $t'$, on-site interaction $U$, chemical potential $\mu$, and
inverse temperature $\beta$ on an $L\times L$ periodic lattice. We use the $\mathrm{SU}(2)$-symmetric pure-spin interaction
decomposition ($\alpha=0$, with $v_0=0$,
$v_{x,y,z}=-U/3$ in Eq.~\eqref{eq:ggw-channel-interaction})~\cite{Li2023,Xiao2026}.
In this subsection we benchmark real-frequency spin-GW and the
covariance longitudinal spin response against independent Matsubara
calculations (8192 imaginary-time points) on a half-filled ($\mu=U/2$,
$t'=0$) $L=24$ paramagnetic lattice.

To compare real- and imaginary-frequency calculations without numerical
analytic continuation, we map real-frequency spectra onto the Matsubara
axis via
the spectral representations
\begin{align}
 G(\mathbf k,i\omega_n)
 &=\int d\omega\,\frac{A(\mathbf k,\omega)}{i\omega_n-\omega},
 \notag\\
 C_M(\mathbf q,i\nu_n)
 &=\int_0^\infty d\Omega\,
   \frac{2\Omega\rho_{zz}(\mathbf q,\Omega)}{\Omega^2+\nu_n^2},
 \label{eq:spectral-projection}
\end{align}
where $\omega_n=(2n+1)\pi/\beta$, $\nu_n=2n\pi/\beta$, and
$\rho_{zz}(\mathbf q,\Omega)=-\operatorname{Im}\chi^R_{zz}(\mathbf q,\Omega)/\pi$.
Global accuracy is measured by the complex relative $L_2$ error
$\|X-X_{\mathrm{ref}}\|_2/\|X_{\mathrm{ref}}\|_2$ over the first ten
positive fermionic ($n=0\text{--}9$) or nine bosonic ($n=0\text{--}8$)
Matsubara frequencies. We also check pointwise errors at each $n$ and
$\eta\to 0$ extrapolations.

\begin{figure*}[tbp]
 \centering
 \panelrow{0.86\textwidth}{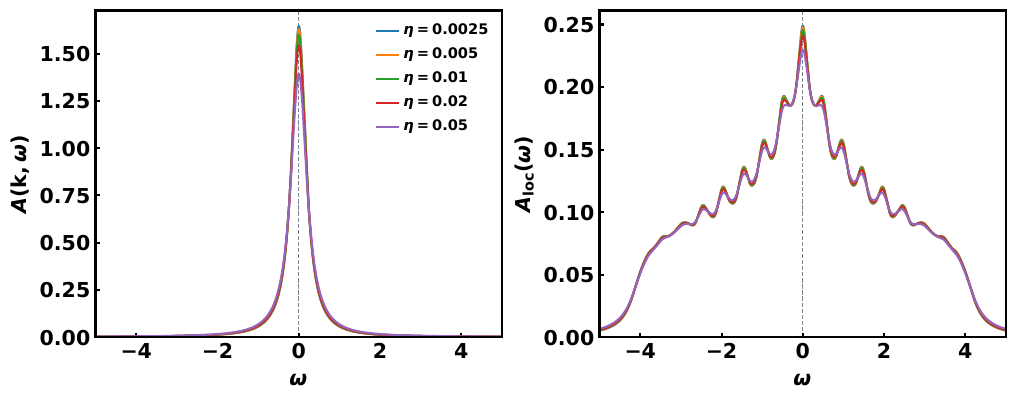}{(a)}{(b)}\\[1pt]
 \panelrow{0.86\textwidth}{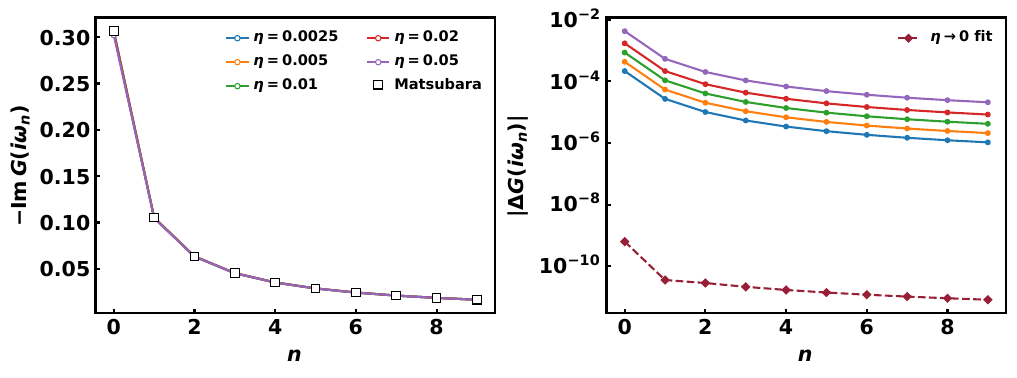}{(c)}{(d)}
 \caption{Real-frequency spin-GW benchmark in the paramagnetic state at
 $L=24$, $U=2$, $\mu=1$, $\beta=1$, and $t'=0$. (a)~Antinodal spectral
 function $A(\mathbf k,\omega)$ at $\mathbf k=(\pi,0)$ and (b)~local
 spectral function $A_{\mathrm{loc}}(\omega)$ for
 $\eta=0.0025\text{--}0.05$. (c)~Matsubara Green's function
 $-\operatorname{Im}G(i\omega_n)$ at $\mathbf k=(\pi,0)$ ($n=0\text{--}9$)
 from Eq.~\eqref{eq:spectral-projection} compared with the independent
 $\eta=0$ Matsubara solution (open squares). (d)~Absolute error
 $|G_{\mathrm{real}}(i\omega_n)-G_{\mathrm{Mat}}(i\omega_n)|$ for finite
 $\eta$ and for the five-point quadratic $\eta\to 0$ extrapolation over
 $\eta\in[0.0025,0.01]$ (dashed line with diamonds).}
 \label{fig:para-sgw}
\end{figure*}

Figure~\ref{fig:para-sgw} shows the paramagnetic spin-GW benchmark at
$U=2$, $\mu=1$, and $\beta=1$ across broadenings $\eta\in[0.0025,0.05]$.
In Figs.~\ref{fig:para-sgw}(a) and \ref{fig:para-sgw}(b), both the
antinodal spectrum $A(\mathbf k,\omega)$ at $\mathbf k=(\pi,0)$ and the
local spectrum $A_{\mathrm{loc}}(\omega)$ remain strictly positive,
conserve spectral weight, and sharpen smoothly as $\eta$ decreases.
Projecting $A(\mathbf k,\omega)$ onto the Matsubara axis via
Eq.~\eqref{eq:spectral-projection} yields smooth convergence to the
independent $\eta=0$ Matsubara solution [Fig.~\ref{fig:para-sgw}(c)].
As shown in Fig.~\ref{fig:para-sgw}(d), a five-point quadratic
$\eta\to 0$ extrapolation over $\eta\in[0.0025,0.01]$ lowers the
pointwise error
$|G_{\mathrm{real}}(i\omega_n)-G_{\mathrm{Mat}}(i\omega_n)|$ at $n=0$
from $2.16\times 10^{-4}$ ($\eta=0.0025$) to $6.31\times 10^{-10}$, and
to $\le 3.6\times 10^{-11}$ for $n\ge 1$. The resulting ten-frequency
relative $L_2$ error is $1.87\times 10^{-9}$. A similar real-frequency
benchmark for the two-sublattice self-consistent spin-GW spectra in the
low-temperature antiferromagnetic branch at $U=4$ is given in
Appendix~\ref{app:af}.

\begin{figure*}[tbp]
 \centering
 \includegraphics[width=0.90\textwidth]{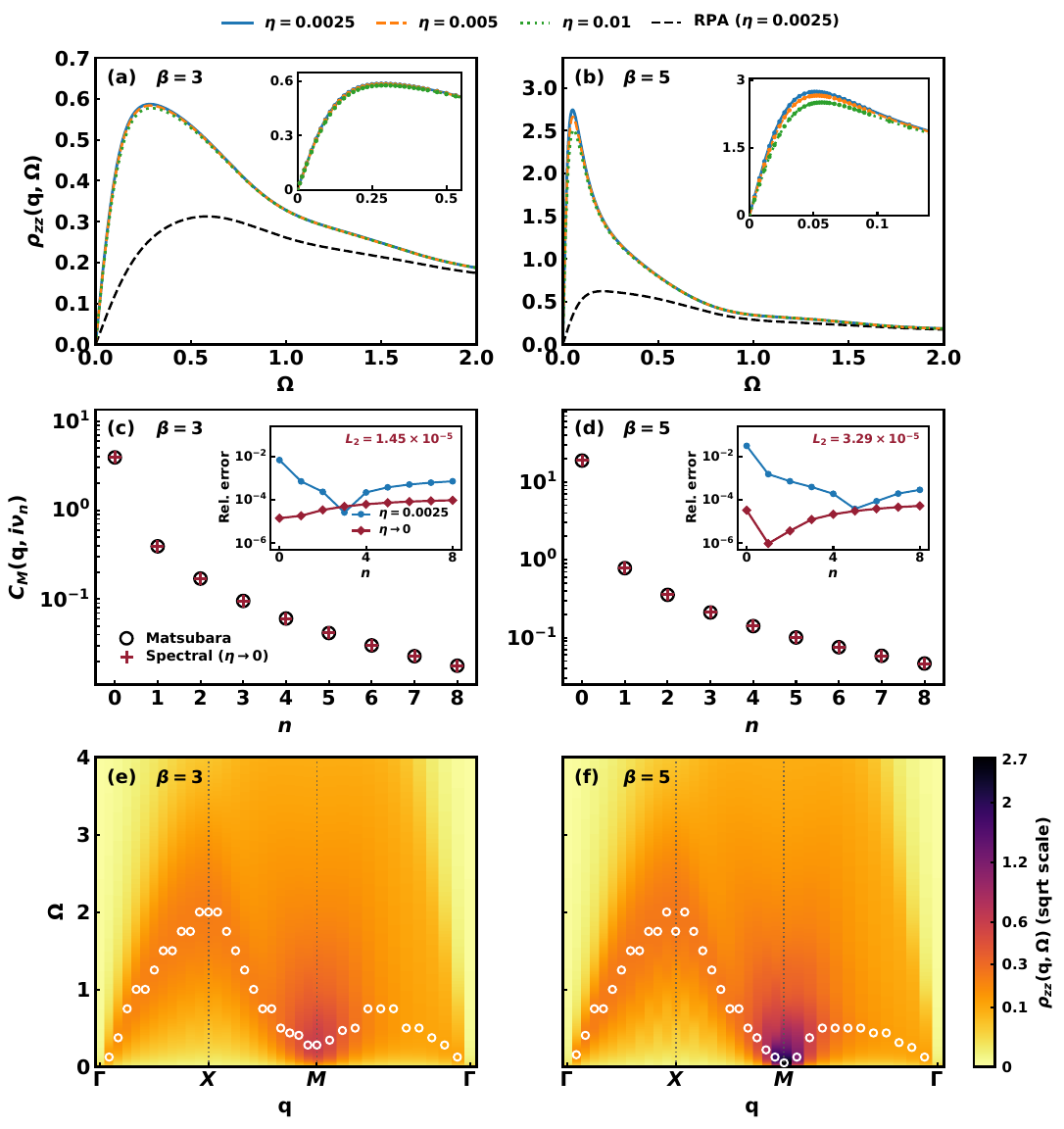}
 \caption{Real-frequency covariance longitudinal spin susceptibility in
 the half-filled paramagnetic state at $L=24$, $U=4$, $\mu=2$, and
 $t'=0$. (a),(b)~Spin spectrum
 $\rho_{zz}(\mathbf q,\Omega)=-\operatorname{Im}\chi_{zz}^R(\mathbf q,\Omega)/\pi$
 at $\mathbf q=(\pi,\pi)$ for (a)~$\beta=3$ and (b)~$\beta=5$.
 Covariance results at $\eta=0.0025, 0.005$, and $0.01$ are compared
 with the RPA result at $\eta=0.0025$; insets zoom in on the
 low-frequency peak. (c),(d)~Bosonic
 Matsubara spin correlator $C_M(\mathbf q,i\nu_n)$ ($n=0\text{--}8$) at
 $\mathbf q=(\pi,\pi)$ comparing the $\eta\to 0$ extrapolated
 real-frequency integral with the independent $\eta=0$ Matsubara result.
 Insets show the relative error
 $|C_M^{\mathrm{real}}-C_M^{\mathrm{Mat}}|/C_M^{\mathrm{Mat}}$ at
 $\eta=0.0025$ and after $\eta\to 0$ extrapolation (relative $L_2$
 errors $1.45\times 10^{-5}$ at $\beta=3$ and $3.29\times 10^{-5}$ at
 $\beta=5$). (e),(f)~Spin spectrum $\rho_{zz}(\mathbf q,\Omega)$ at
 $\eta=0.0025$ along $\Gamma(0,0)\to X(\pi,0)\to M(\pi,\pi)\to \Gamma(0,0)$
 with a shared color scale. White circles mark the peak
 frequency $\Omega_{\mathrm{peak}}(\mathbf q)$ for $\mathbf q\neq\mathbf 0$.}
 \label{fig:para-cov-spin}
\end{figure*}

Figure~\ref{fig:para-cov-spin} presents the real-frequency covariance
longitudinal spin susceptibility $\chi^R_{zz}(\mathbf q,\Omega)$ at
$U=4$, $\mu=2$, and $t'=0$ for $\beta=3$ and $\beta=5$. At the
antiferromagnetic wave vector $\mathbf q=(\pi,\pi)$, the covariance
vertex strongly enhances and softens the low-frequency spin
fluctuations relative to the random-phase approximation (RPA) response
built on the same spin-GW
background [Figs.~\ref{fig:para-cov-spin}(a) and
\ref{fig:para-cov-spin}(b)]. Cooling from $\beta=3$ to $\beta=5$
sharpens the antiferromagnetic paramagnon peak and softens it from
$\Omega_{\mathrm{peak}}\approx 0.28$ to $\approx 0.05$, accompanied by
a nearly fivefold growth of the static susceptibility
$C_M((\pi,\pi),0)=-\operatorname{Re}\chi^R_{zz}((\pi,\pi),0)$.

Projecting $\rho_{zz}((\pi,\pi),\Omega)$ onto the bosonic Matsubara
axis via Eq.~\eqref{eq:spectral-projection} yields close agreement with
independent $\eta=0$ Matsubara calculations across $n=0\text{--}8$
[Figs.~\ref{fig:para-cov-spin}(c) and \ref{fig:para-cov-spin}(d)].
Because the low-frequency antiferromagnetic peak becomes very sharp upon
cooling, denser real-frequency sampling around the peak is needed to
reduce the integration error in Eq.~\eqref{eq:spectral-projection} [see
the insets of Figs.~\ref{fig:para-cov-spin}(a) and
\ref{fig:para-cov-spin}(b)]. With this refined mesh, the three-point
quadratic $\eta\to 0$ extrapolation lowers the relative error by two to
three orders of magnitude below the $\eta=0.0025$ result. Across the
Brillouin zone along $\Gamma\to X\to M\to\Gamma$ at $\eta=0.0025$
[Figs.~\ref{fig:para-cov-spin}(e) and \ref{fig:para-cov-spin}(f)], the
peak-frequency ridge (white circles) rises to $\Omega\approx 2$ near
$X(\pi,0)$ and drops toward $M(\pi,\pi)$. Cooling from $\beta=3$ to
$\beta=5$ concentrates strong low-frequency spectral weight into a
narrow antiferromagnetic hotspot near $M$.

\subsection{Paramagnetic post-GW benchmark and spectral evolution}
\label{subsec:para-u4-evolution}

\begin{figure*}[tbp]
 \centering
 \includegraphics[width=0.98\textwidth]{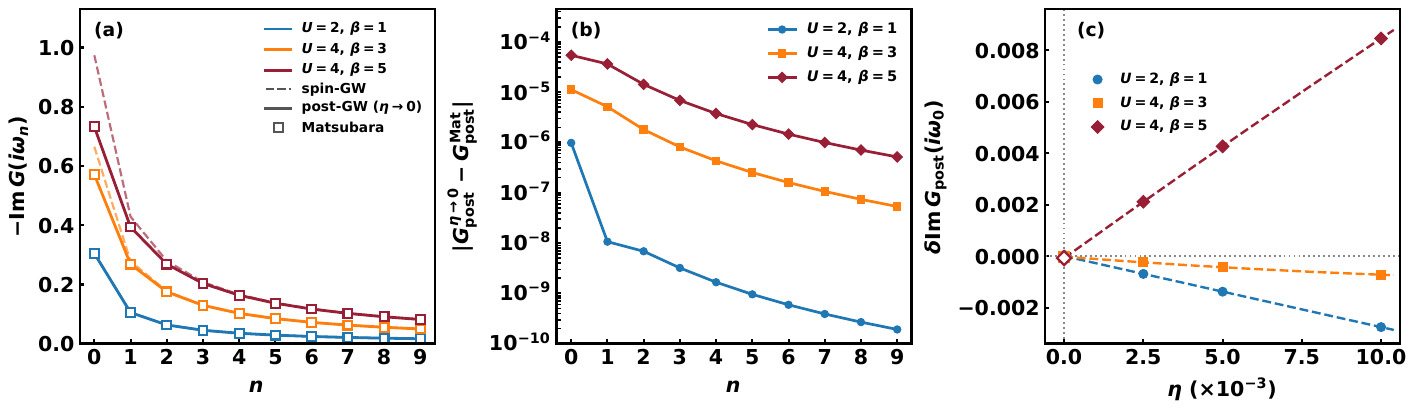}
 \caption{Post-GW Matsubara benchmark at the antinode
 $\mathbf k=(\pi,0)$ ($L=24$, $\mu=U/2$, $t'=0$) for $(U=2,\beta=1)$,
 $(U=4,\beta=3)$, and $(U=4,\beta=5)$. (a)~Matsubara Green's function
 $-\operatorname{Im}G(i\omega_n)$ ($n=0\text{--}9$) comparing parent
 spin-GW (dashed lines), $\eta\to 0$ extrapolated real-frequency post-GW
 (solid lines), and independent $\eta=0$ Matsubara post-GW (open
 squares). (b)~Absolute error
 $|G_{\mathrm{post}}^{\eta\to 0}(i\omega_n)-G_{\mathrm{post}}^{\mathrm{Mat}}(i\omega_n)|$
 (relative $L_2$ errors over $n=0\text{--}9$ are $2.91\times 10^{-6}$,
 $1.81\times 10^{-5}$, and $7.13\times 10^{-5}$). (c)~Relative error at
 the first Matsubara frequency $i\omega_0$ versus $\eta$
 for $\eta=0.0025, 0.005$, and $0.01$, together with three-point
 quadratic fits to $\eta=0$.}
 \label{fig:para-post-benchmark}
\end{figure*}

To include the covariance spin fluctuations in the single-particle
Green's function, we perform a full-momentum one-shot post-GW
update~\cite{Li2026}. Specifically, we replace the RPA dynamical
screened interaction $W_{\mathrm c}$ in all three spin channels by the
covariance result $W_{\mathrm c}^R(q)=v^2\chi^R_{zz,\mathrm{cov}}(q)$
($v=-U/3$), while keeping the internal spin-GW Green's function and
static self-energy $\Sigma_{\mathrm{static}}=\Sigma_{\mathrm F}$ fixed
($\Sigma_{\mathrm H}=0$ in paramagnetic spin-GW). A single Dyson update
then gives
$G_{\mathrm{post}}^{-1}=G_0^{-1}-\Sigma_{\mathrm{static}}-\Sigma_{\mathrm c,\mathrm{post}}$.
Figure~\ref{fig:para-post-benchmark} tests this real-frequency post-GW
update against independent Matsubara calculations at three half-filled
paramagnetic parameter points: $(U=2,\beta=1)$, $(U=4,\beta=3)$, and
$(U=4,\beta=5)$. Even as the vertex-corrected shift at
$\mathbf k=(\pi,0)$ grows strongly with correlation strength, the
$\eta\to 0$ real-frequency curves accurately match the independent
Matsubara data [Fig.~\ref{fig:para-post-benchmark}(a)]. The pointwise
errors decay rapidly with $n$ [Fig.~\ref{fig:para-post-benchmark}(b)],
and the finite-$\eta$ deviations at $\omega_0$ extrapolate smoothly to
zero [Fig.~\ref{fig:para-post-benchmark}(c)].

Having verified the real-frequency post-GW update against independent
Matsubara calculations, we now turn to the direct real-frequency
spectral evolution upon cooling from $\beta=3$ to $\beta=5$ at $U=4$.

\begin{figure*}[tbp]
 \centering
 \includegraphics[width=0.93\textwidth]{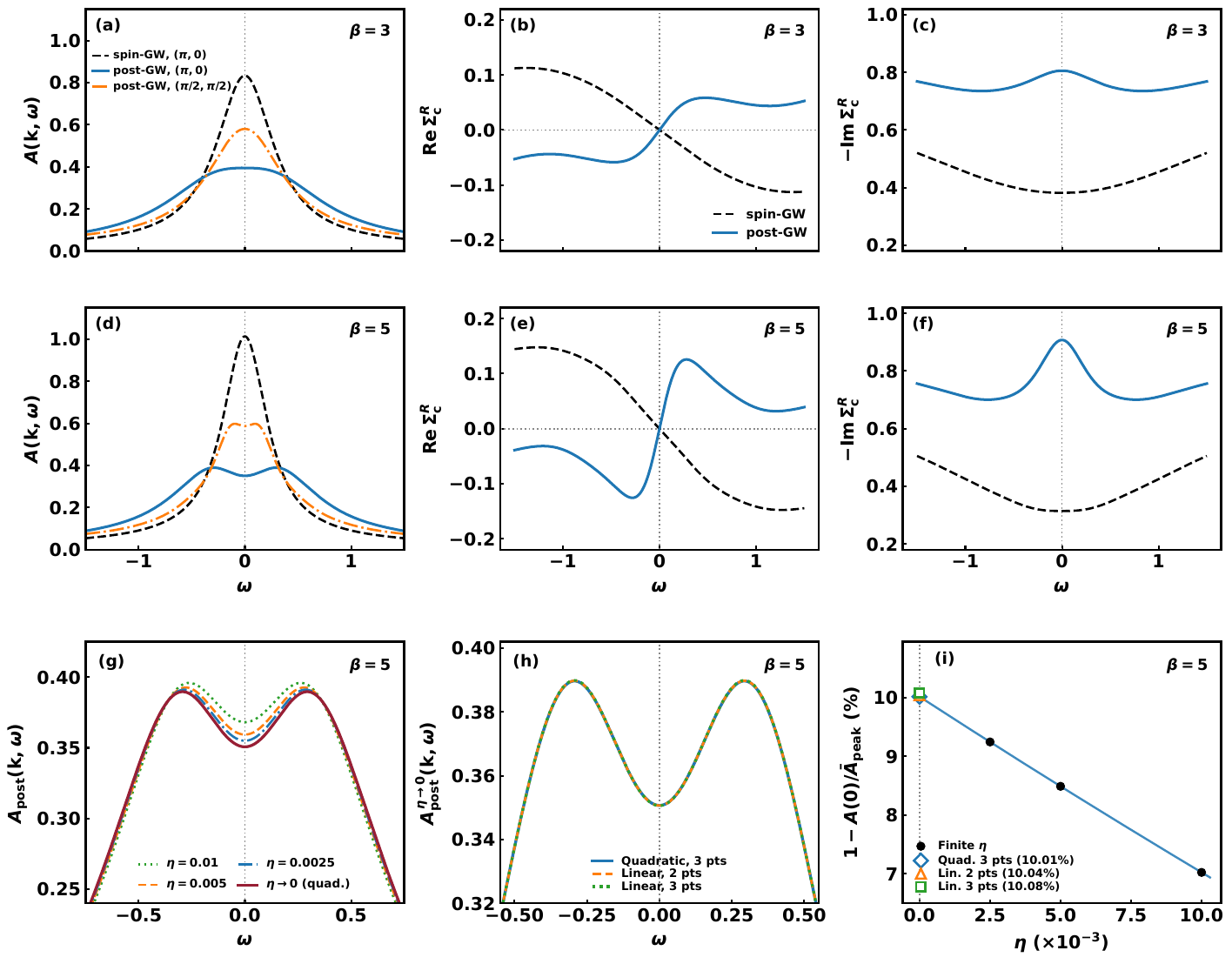}
 \caption{Real-frequency post-GW spectra, self-energies, and $\eta\to 0$
 convergence in the half-filled paramagnetic state at $L=24$, $U=4$,
 $\mu=2$, and $t'=0$. Top row [(a)--(c)]: $\beta=3$; middle row
 [(d)--(f)]: $\beta=5$ (three-point quadratic $\eta\to 0$ extrapolations
 from $\eta=0.0025, 0.005, 0.01$). (a),(d)~Spectral function
 $A(\mathbf k,\omega)$ comparing antinodal spin-GW and post-GW at
 $\mathbf k=(\pi,0)$ with nodal post-GW at $\mathbf k=(\pi/2,\pi/2)$.
 (b),(e)~Real part $\operatorname{Re}\Sigma_{\mathrm c}^R(\mathbf k,\omega)$
 and (c),(f)~scattering rate
 $-\operatorname{Im}\Sigma_{\mathrm c}^R(\mathbf k,\omega)$ at
 $\mathbf k=(\pi,0)$ for spin-GW and post-GW. Bottom row [(g)--(i)]:
 $\eta$ convergence of the $\beta=5$ antinodal post-GW dip.
 (g)~Low-frequency spectrum at $\eta=0.01, 0.005, 0.0025$ and its
 quadratic $\eta\to 0$ limit. (h)~Comparison of quadratic and linear
 $\eta\to 0$ extrapolations. (i)~Central dip depth
 $1-A(0)/\bar A_{\mathrm{peak}}$ versus $\eta$ and its $\eta\to 0$
 limits.}
 \label{fig:para-u4-evolution}
\end{figure*}

Figure~\ref{fig:para-u4-evolution} compares the $\eta\to 0$ extrapolated
spectral functions and retarded correlation self-energies at $\beta=3$
[Figs.~\ref{fig:para-u4-evolution}(a)--\ref{fig:para-u4-evolution}(c)]
and $\beta=5$
[Figs.~\ref{fig:para-u4-evolution}(d)--\ref{fig:para-u4-evolution}(f)].
At $\beta=3$, spin-GW yields a sharp antinodal quasiparticle peak at
$\omega=0$, whereas the post-GW update strongly damps and flattens the
antinodal spectrum into a broad single maximum while leaving a sharper
central peak at the node $\mathbf k=(\pi/2,\pi/2)$
[Fig.~\ref{fig:para-u4-evolution}(a)]. Cooling to $\beta=5$ causes a clear qualitative change at the antinode
[Fig.~\ref{fig:para-u4-evolution}(d)]. While spin-GW continues to
sharpen its single central peak, the antinodal post-GW spectrum forms a
local minimum at $\omega=0$ between two symmetric side peaks near
$\omega\approx\pm 0.29$. By contrast, the nodal post-GW spectrum stays
much taller near $\omega=0$ without a clear dip, showing strong
nodal--antinodal anisotropy~\cite{Schafer2021,Li2026}.

The microscopic origin of this restructuring is directly visible in the
antinodal retarded correlation self-energy
$\Sigma_{\mathrm c}^R(\mathbf k,\omega)$
[Figs.~\ref{fig:para-u4-evolution}(b),
\ref{fig:para-u4-evolution}(c), \ref{fig:para-u4-evolution}(e), and
\ref{fig:para-u4-evolution}(f)]. In spin-GW, the scattering rate
$-\operatorname{Im}\Sigma_{\mathrm c}^R(\mathbf k,\omega)$ exhibits a
local minimum at $\omega=0$ and
$\operatorname{Re}\Sigma_{\mathrm c}^R(\mathbf k,\omega)$ has a negative
Fermi-liquid-like zero-frequency slope at both temperatures. In post-GW, enhanced spin fluctuations reverse both low-frequency
features already at $\beta=3$, producing a zero-frequency peak in
$-\operatorname{Im}\Sigma_{\mathrm c}^R$ and a positive real-part slope. Upon
cooling to $\beta=5$, this zero-frequency scattering-rate peak sharpens
while the positive slope of $\operatorname{Re}\Sigma_{\mathrm c}^R$
steepens dramatically, suppressing spectral weight at $\omega=0$ and
pushing the spectral maxima outward to produce the double-peak structure
in Fig.~\ref{fig:para-u4-evolution}(d).

Figures~\ref{fig:para-u4-evolution}(g)--\ref{fig:para-u4-evolution}(i)
confirm that this antinodal dip at $\beta=5$ is not a finite-$\eta$
artifact. The double-peak structure is already present at all three
finite broadenings and deepens monotonically as $\eta$ decreases
[Fig.~\ref{fig:para-u4-evolution}(g)], while the linear and quadratic
$\eta\to 0$ extrapolations are nearly identical
[Fig.~\ref{fig:para-u4-evolution}(h)]. Across all extrapolation schemes,
the dip depth converges smoothly to roughly $10\%$
[Fig.~\ref{fig:para-u4-evolution}(i)], showing that for this
paramagnetic post-GW antinodal spectrum, the shallow pseudogap-like dip
survives the $\eta\to 0$ extrapolation.

\begin{figure*}[tbp]
 \centering
 \includegraphics[width=0.90\textwidth]{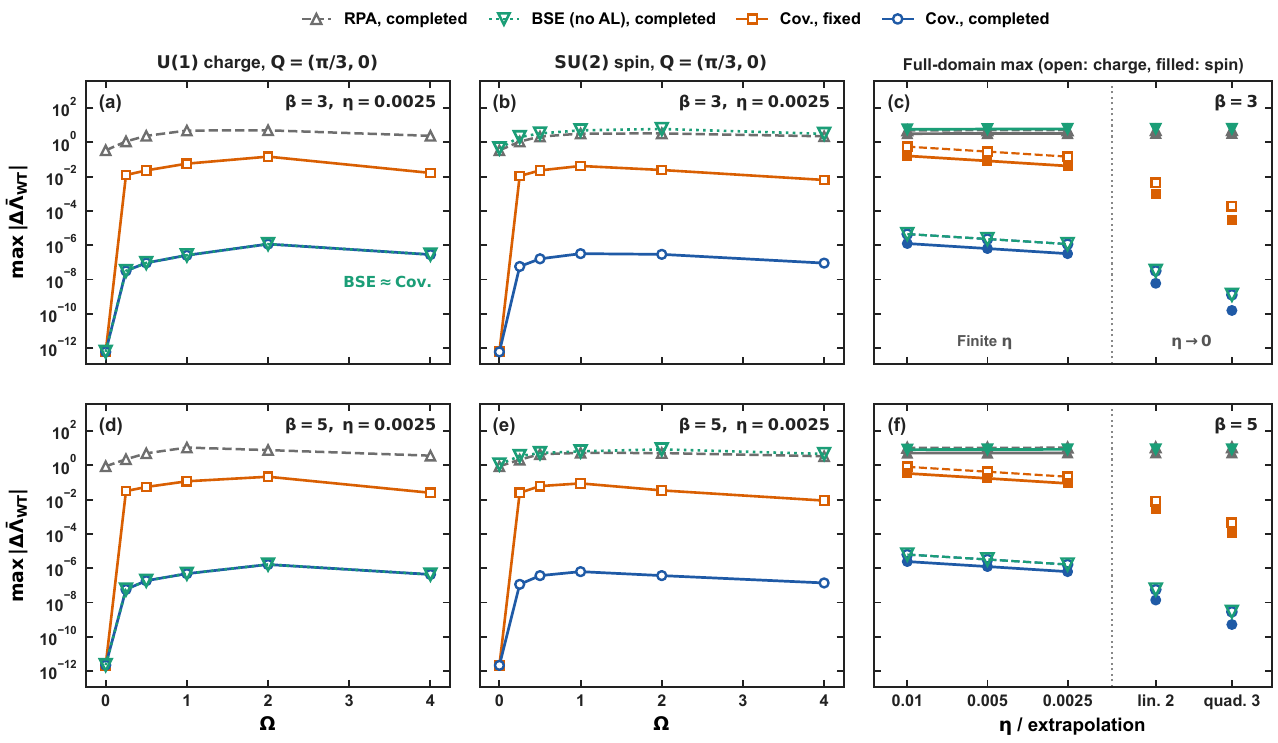}
 \caption{Real-frequency $U(1)$ charge and $\mathrm{SU}(2)$ spin
 Ward--Takahashi identity checks at $L=24$, $U=4$, $\mu=2$, and $t'=0$.
 Panels show the maximum residual
 $\max|\Delta\overline\Lambda_{\mathrm{WT}}|$ over all four contour
 blocks, all $576$ internal momenta, and $|\omega|,|\omega+\Omega|\le 6$.
 Top row [(a)--(c)]: $\beta=3$; bottom row [(d)--(f)]: $\beta=5$.
 (a),(d)~$U(1)$ charge and (b),(e)~$\mathrm{SU}(2)$ spin ($S^z$) scans
 along $\mathbf Q=(\pi/3,0)$ for $\Omega\in\{0,0.25,0.5,1,2,4\}$. Curves
 compare completed RPA, completed BSE (MT without AL), fixed-kernel
 covariance, and completed covariance at $\eta=0.0025$.
 (c),(f)~Overall maxima across $\mathbf Q=(\pi/3,0)$ and $(\pi/2,\pi/4)$
 for charge (open, dashed) and spin (filled, solid) at
 $\eta=0.01, 0.005$, and $0.0025$, alongside the linear (\texttt{lin.\ 2})
 and quadratic (\texttt{quad.\ 3}) $\eta\to 0$ extrapolations.}
 \label{fig:para-wti}
\end{figure*}

\subsection{Charge and spin Ward--Takahashi identities}
\label{subsec:para-wti}

A fundamental criterion for a consistent many-body approximation is
whether it preserves the WTIs~\cite{BaymKadanoff1961,Baym1962}.
Previous GW+covariance WTI checks were carried out on the
imaginary-frequency axis~\cite{Li2023}. Here, we instead formulate and
verify the WTIs directly on the real-frequency Keldysh contour across
all four branch blocks. We test both the $U(1)$ charge ($a=0$) and
$\mathrm{SU}(2)$ spin ($a\in\{x,y,z\}$) identities, with generators
$\sigma^a$ and densities $S_i^a=c_i^\dagger\sigma^a c_i$. All tests use
the same half-filled paramagnetic spin-GW background ($L=24$, $U=4$,
$\mu=2$, $t'=0$, $\alpha=0$) at $\beta\in\{3,5\}$ and
$\eta\in\{0.0025,0.005,0.01\}$ (Appendix~\ref{app:wti}).
Under an equal-branch physical gauge transformation of the site
potential $\varphi^a$ ($\varphi^a=-\phi^a$ relative to
Sec.~\ref{subsec:covariant-ggw}) and Peierls bond gauge fields
$A_\delta^a$ ($a\in\{0,x,y,z\}$, Appendix~\ref{app:wti-derivation}), we
contract the physical-source vertices into
\begin{align}
 \overline\Gamma_{\mathrm{WT}}^{a,\kappa\lambda}(k;Q)
 &=\Omega\,\overline\Gamma_{G,\varphi^a}^{\kappa\lambda}(k;Q)
  +\sum_\delta\widehat Q_\delta\,\overline\Gamma_{G,A_\delta^a}^{\kappa\lambda}(k;Q),\notag\\
 \overline\Lambda_{\mathrm{WT}}^{a,\kappa\lambda}(k;Q)
 &=-\sum_{\kappa',\lambda'=\pm}s_{\kappa'} s_{\lambda'}\,G^{\kappa\kappa'}(k+Q)\notag\\
 &\quad{}\times\overline\Gamma_{\mathrm{WT}}^{a,\kappa'\lambda'}(k;Q)\,G^{\lambda'\lambda}(k),
 \label{eq:real-wti-contracted}
\end{align}
with $\widehat Q_\delta=2\sin(\mathbf Q\cdot\boldsymbol\delta/2)$.
For a gauge-covariant bare inverse, the resulting four-block contour WTI reads
\begin{align}
 \overline\Gamma_{\mathrm{WT}}^{a,\kappa\lambda}(k;Q)
 &=\sigma^a[G^{-1}]^{\kappa\lambda}(k)-[G^{-1}]^{\kappa\lambda}(k+Q)\sigma^a,\notag\\
 \overline\Lambda_{\mathrm{WT}}^{a,\kappa\lambda}(k;Q)
 &=\sigma^a G^{\kappa\lambda}(k)-G^{\kappa\lambda}(k+Q)\sigma^a,
 \label{eq:real-wti-targets}
\end{align}
for $\kappa\lambda\in\{++,+-,-+,--\}$, where $G^{-1}=S(G_{\mathrm{mat}})^{-1}S$.
At finite broadening $\eta>0$, holding the free statistical-regulator
kernel $B_\eta(\omega)$ fixed while varying only the Hamiltonian
sources (the \emph{fixed} prescription) omits an $O(\eta)$ bare drive
at $\Omega\neq 0$, leaving a finite violation even for noninteracting
electrons. Transforming
$B_\eta$ jointly with the sources (the \emph{completed} prescription,
Appendix~\ref{app:wti-derivation}) adds a statistical-kernel term to
all four blocks of the bare vertex,
\begin{align}
 \overline\Gamma_{0,\mathrm{WT}}^{a,\mathrm{completed}}(k;Q)
 &=\bigl[-\Omega+\varepsilon_{\mathbf k+\mathbf Q}-\varepsilon_{\mathbf k}\bigr]S\sigma^a\notag\\
 &\quad{}-2i\eta\bigl[f_\beta(\omega)-f_\beta(\omega+\Omega)\bigr]J\sigma^a,
 \label{eq:real-wti-completed-bare}
\end{align}
where $J$ is the $2\times 2$ all-ones matrix.
Equation~\eqref{eq:real-wti-completed-bare} enters directly as the bare
vertex of the covariance equations, so the completed interacting vertex
includes the statistical-kernel response [Eq.~\eqref{eq:app-wti-completed}],
while the right-hand sides of Eq.~\eqref{eq:real-wti-targets} remain
unchanged; at $\Omega=0$ the two prescriptions coincide.

Figure~\ref{fig:para-wti} summarizes the WTI residuals across the same
transfer momenta and frequencies for both the charge and spin
channels---$\mathbf Q=(\pi/3,0)$ and $(\pi/2,\pi/4)$---measured by
$\max|\Delta\overline\Lambda_{\mathrm{WT}}|$ over all four contour
blocks, all $576$ internal momenta, and $|\omega|,|\omega+\Omega|\le 6$
(with $\eta\to 0$ extrapolations applied separately to the left- and
right-hand sides of the WTI before taking the residual). At $\Omega=0$,
the fixed and completed prescriptions coincide, and the full covariance
WTI residuals are of order $10^{-12}$. For
$\Omega>0$ the fixed prescription develops a large finite-$\eta$ error
($\sim 10^{-2}\text{--}10^{-1}$ at $\eta=0.0025$). Including the
statistical-kernel term in Eq.~\eqref{eq:real-wti-completed-bare}
suppresses the finite-$\eta$ residual by roughly five orders of
magnitude to $10^{-7}\text{--}10^{-6}$ (dominated by finite
frequency-window truncation), and the $\eta\to 0$ extrapolations lower
it further in both channels [Figs.~\ref{fig:para-wti}(c),(f)].

In addition, we compare two other vertex-function truncations in
Fig.~\ref{fig:para-wti}: RPA ($\Gamma_G=\gamma-\Gamma_{\mathrm H}$)
and the Bethe--Salpeter-equation (BSE) truncation~\cite{Strinati1988,Li2023}. Here BSE retains the
Hartree, static Fock, and dynamical MT vertices while dropping the AL
term ($\Gamma_{\mathrm{AL}}\propto G\,\delta W$). RPA breaks both the
$U(1)$ charge and $\mathrm{SU}(2)$ spin WTIs, with large residuals that
remain even as $\eta\to 0$. By contrast, BSE satisfies the $U(1)$
charge WTI as well as full covariance
[Figs.~\ref{fig:para-wti}(a),(c),(d),(f)], but breaks the
$\mathrm{SU}(2)$ spin WTI [Figs.~\ref{fig:para-wti}(b),(c),(e),(f)].
This difference comes from a general gauge-covariance property: under a
$U(1)$ gauge transformation, the AL term vanishes strictly
($\delta P=\delta W=0$), whereas under a non-Abelian $\mathrm{SU}(2)$
transformation it is generally nonzero and cancels the commutators
missed by the dynamical MT term (Appendix~\ref{app:wti-al}). Thus, the charge WTI alone is not
enough to confirm the completeness of the vertex corrections, while the
$\mathrm{SU}(2)$ spin WTI directly exposes the key role of the AL term.
Further numerical checks, including solver residuals, transverse-$S^+$
results, and frequency-window tests (Table~\ref{tab:wti-sensitivity}),
are given in Appendix~\ref{app:wti-numerics}.

\section{Conclusion and outlook}
\label{sec:conclusion}

We have developed a unified real-frequency framework for computing one-
and two-particle correlation functions directly on the closed two-branch
Keldysh contour~\cite{Keldysh1965}, and tested it within the
self-consistent GGW approximation. Thermal equilibrium enters directly
through the KMS boundary condition~\cite{Kubo1957,Martin1959}, so
single-particle spectra and dynamical susceptibilities are obtained
without numerical analytic continuation from imaginary frequencies. On
the half-filled paramagnetic two-dimensional Hubbard model, our
real-frequency spin-GW, post-GW, and covariance results match
independent Matsubara calculations through the spectral representation
as $\eta\to 0$. In particular, real-frequency post-GW~\cite{Li2026}
captures strong low-frequency spin-fluctuation scattering and develops a
shallow antinodal pseudogap-like dip at $\mathbf k=(\pi,0)$ that
survives the $\eta\to 0$ limit, while the nodal spectrum at
$\mathbf k=(\pi/2,\pi/2)$ remains metallic.

We also proved and numerically verified the $U(1)$ charge and
$\mathrm{SU}(2)$ spin WTIs~\cite{BaymKadanoff1961,Baym1962} directly on
the real-frequency Keldysh contour, extending earlier
imaginary-frequency WTI studies of GW+covariance~\cite{Li2023} to all
four real-frequency branch blocks. Our general spin-matrix proof assumes
neither paramagnetism nor translational invariance. Under a $U(1)$
pure-gauge transformation, the AL term vanishes, whereas in the
$\mathrm{SU}(2)$ channel it cancels the non-Abelian commutators missed
by the MT vertex. Numerically, the finite-$\eta$ statistical-kernel
completion restores both identities across all four contour blocks, with
$\eta\to 0$ extrapolated residuals of $10^{-10}\text{--}10^{-9}$. By
contrast, RPA breaks both identities, while the MT-only BSE truncation
preserves only the $U(1)$ charge WTI and breaks the $\mathrm{SU}(2)$
spin WTI. This directly confirms that the AL term is essential for full
gauge covariance.

Importantly, this equilibrium real-frequency framework is not limited to
spin-GW. Because the covariance equations follow from functional
derivatives of the self-consistent one-body equations on the two-branch
contour, the same formulation extends naturally to other conserving and
self-consistent many-body approximations~\cite{BaymKadanoff1961,Baym1962},
including alternative interaction decompositions~\cite{Sun2021},
fluctuation-exchange or $T$-matrix theories~\cite{Bickers1989}, and
higher-order diagrammatic schemes~\cite{Rohringer2018}. Likewise, it
accommodates different approaches to two-particle correlations---such as
full covariance linear response~\cite{Li2023}, Bethe--Salpeter vertex
truncations~\cite{Strinati1988}, and RPA---across spin, charge,
current--current, and pairing channels, in both symmetric and
symmetry-broken phases~\cite{Xiong2025,Xiao2026}. It therefore provides
a conserving real-frequency basis for computing spectral functions, spin
excitations, optical conductivity, and dc transport for direct
comparison with experiments.

\begin{acknowledgments}
The authors are very grateful to Hui Li, Yingze Su, and Ruitao Xiao for
valuable discussions. This work is supported by the National Natural
Science Foundation of China (Grant No.~12174006) and the
High-performance Computing Platform of Peking University.
\end{acknowledgments}

\appendix
\section{Keldysh equations and KMS closure on the real-time contour}
\label{app:keldysh}

This appendix derives the retarded/advanced definitions, KMS boundary
condition, decoupled Keldysh Dyson and screening equations, and KMS
closure of the GGW cycle on the closed real-time contour $C=C_+\cup C_-$
[Fig.~\ref{fig:time-contours}(a)].

\subsection{Generating functional and KMS boundary condition}
\label{app:keldysh-kms}

Keeping the real-time endpoints $t_0,t_f$ finite initially, let
$\rho_\beta=e^{-\beta H_\mu}/\operatorname{Tr}(e^{-\beta H_\mu})$ with
$H_\mu=H-\mu N$, and evolve forward along $C_+$ and backward along $C_-$
with independent sources $\phi^+$ and $\phi^-$:
\begin{equation}
 Z[\phi^+,\phi^-]
 =\operatorname{Tr}\!\left[
  \rho_\beta\,U_{\phi^-}(t_0,t_f)\,U_{\phi^+}(t_f,t_0)
 \right],
 \label{eq:app-generating}
\end{equation}
which satisfies $Z[\phi,\phi]=1$ for equal physical
sources~\cite{Schwinger1961,Keldysh1965,Chou1985,Kamenev2009}. Sending
$t_0\to-\infty$ and $t_f\to+\infty$ in thermal equilibrium assumes
decay of transient initial correlations, so the Dyson equation closes
purely on $C$ while $\rho_\beta$ fixes the equilibrium boundary
condition~\cite{KadanoffBaym1962,Stefanucci2013}.

At $\phi=0$, time evolution is generated by $H_\mu$, so
$e^{-\beta H_\mu}c_\alpha(t)e^{\beta H_\mu}=c_\alpha(t+i\beta)$. By cyclicity
of the trace, for $\tau=t_1-t_2$,
\begin{align}
 G_{\alpha\alpha'}^{-+}(\tau)
 &=-i\operatorname{Tr}\!\left[\rho_\beta c_\alpha(\tau)c_{\alpha'}^\dagger(0)\right]
 \notag\\
 &=-i\operatorname{Tr}\!\left[\rho_\beta c_{\alpha'}^\dagger(0)c_\alpha(\tau+i\beta)\right]
 =-G_{\alpha\alpha'}^{+-}(\tau+i\beta).
 \label{eq:app-kms-time}
\end{align}
Under the Fourier convention $M_{ij}^{\kappa\lambda}(\mathbf R,t)=
\int_k e^{i\mathbf k\cdot\mathbf R-i\omega t}M_{ij}^{\kappa\lambda}(k)$, we have
$G^{+-}(\tau+i\beta)=\int_k e^{i\mathbf k\cdot\mathbf R-i\omega\tau}
e^{\beta\omega}G^{+-}(k)$, hence $G^{-+}(k)=-e^{\beta\omega}G^{+-}(k)$.
For bosonic operators such as $\rho^a$, both off-diagonal components
carry the same $-i$ prefactor, yielding the bosonic KMS relation
$Y^{-+}(q)=e^{\beta\nu}Y^{+-}(q)$~\cite{Kubo1957,Martin1959}.

\subsection{Keldysh rotation and component Dyson equations}
\label{app:keldysh-rotation}

Separating any instantaneous $\delta(t_1-t_2)$ contribution entering
$M^{\kappa\lambda}$ with $S_{\kappa\lambda}$, the retarded and advanced kernels are defined
by
\begin{align}
 M^{R/A}(1,2)&=M^{R/A}_{\mathrm{inst}}(1,2)\notag\\
 &\quad{}\pm\theta[\pm(t_1-t_2)]\bigl[M^{-+}(1,2)-M^{+-}(1,2)\bigr],
 \label{eq:app-retarded-advanced}
\end{align}
with $M^R_{\mathrm{inst}}=M^A_{\mathrm{inst}}$ (so instantaneous terms
cancel in both $M^{++}+M^{--}$ and $A_M$), which yields
Eq.~\eqref{eq:ggw-branch-spectral}. Introduce the symmetric orthogonal
Keldysh rotation matrix~\cite{Keldysh1965,Rammer1986,Kamenev2009}
\begin{equation}
 L=\frac{1}{\sqrt2}\begin{pmatrix}1&1\\1&-1\end{pmatrix},
 \qquad L^{\mathsf T}=L=L^{-1}.
 \label{eq:app-keldysh-L}
\end{equation}
For any two-point kernel $M$ satisfying $M^{++}+M^{--}=M^{+-}+M^{-+}$
and Eq.~\eqref{eq:ggw-branch-spectral}, the transformed matrix
$\widetilde{\mathbf M}=L\mathbf M SL$ is upper triangular:
\begin{equation}
 \widetilde{\mathbf M}
 =\begin{pmatrix}M^R & M^K\\ 0 & M^A\end{pmatrix},
 \qquad M^K=M^{+-}+M^{-+}.
 \label{eq:app-keldysh-upper}
\end{equation}
Instantaneous kernels $M^{\kappa\lambda}=S_{\kappa\lambda}m$ satisfy
$L(Sm)SL=m\mathbf 1$, so $M^R=M^A=m$ and $M^K=0$. Because $L^2=\mathbf 1$,
the matrix product in Eq.~\eqref{eq:ggw-frequency-branch-closure} maps
to ordinary multiplication,
$L(\mathbf A S\mathbf B)SL=\widetilde{\mathbf A}\widetilde{\mathbf B}$.

Applying this transformation to the first line of
Eq.~\eqref{eq:ggw-frequency-branch-closure} gives
$\widetilde{\mathbf G}=\widetilde{\mathbf G}_0+
\widetilde{\mathbf G}_0\widetilde{\boldsymbol\Sigma}\widetilde{\mathbf G}$.
Its diagonal blocks yield $G^{R/A}=[(G_0^{R/A})^{-1}-\Sigma^{R/A}]^{-1}$,
while its $(1,2)$ block gives
\begin{equation}
 (1-G_0^R\Sigma^R)G^K=G_0^K(1+\Sigma^A G^A)+G_0^R\Sigma^K G^A.
 \label{eq:app-keldysh-gk-raw}
\end{equation}
Left-multiplying by $(1-G_0^R\Sigma^R)^{-1}=1+G^R\Sigma^R$ and using
$(1+G^R\Sigma^R)G_0^R=G^R$ yields
\begin{equation}
 G^K=(1+G^R\Sigma^R)G_0^K(1+\Sigma^A G^A)+G^R\Sigma^K G^A.
 \label{eq:app-keldysh-gk}
\end{equation}
Combining Eq.~\eqref{eq:app-keldysh-gk} with the spectral identity
\begin{align}
 G^R-G^A
 &=G^R\bigl[(G^A)^{-1}-(G^R)^{-1}\bigr]G^A\notag\\
 &=(1+G^R\Sigma^R)(G_0^R-G_0^A)(1+\Sigma^A G^A)\notag\\
 &\quad{}+G^R(\Sigma^R-\Sigma^A)G^A
 \label{eq:app-spectral-diff}
\end{align}
and $G^{\pm\mp}=\frac12[G^K\mp(G^R-G^A)]$ (using
$G^R-G^A=G^{-+}-G^{+-}$) gives the decoupled Dyson equations
\begin{align}
 G^{R/A}(k)&=\bigl[(G_0^{R/A}(k))^{-1}-\Sigma^{R/A}(k)\bigr]^{-1},\notag\\
 G^{\pm\mp}(k)&=(1+G^R\Sigma^R)G_0^{\pm\mp}(1+\Sigma^A G^A)
  +G^R\Sigma^{\pm\mp}G^A,
 \label{eq:app-keldysh-dyson}
\end{align}
with all factors on the right-hand side evaluated at $k$.

For the free propagator~\eqref{eq:ggw-free-input},
$G_0^R-G_0^A=-2i\eta G_0^R G_0^A$, so $G_0^{+-}=2i\eta f_\beta(\omega)
G_0^R G_0^A$. Using $(1+G^R\Sigma^R)G_0^R=G^R$ and
$G_0^A(1+\Sigma^A G^A)=G^A$, the boundary term in
Eq.~\eqref{eq:app-keldysh-dyson} simplifies to
\begin{equation}
 (1+G^R\Sigma^R)G_0^{+-}(k)(1+\Sigma^A G^A)
 =2i\eta f_\beta(\omega)G^R(k)G^A(k),
 \label{eq:app-boundary-term}
\end{equation}
and similarly $-2i\eta[1-f_\beta(\omega)]G^RG^A$ for $G^{-+}$.
Where $\operatorname{Im}\Sigma^R(k)\neq 0$, Eq.~\eqref{eq:app-boundary-term}
vanishes as $\eta\to 0^+$ and $G^{\pm\mp}\to G^R\Sigma^{\pm\mp}G^A$.
Where $\operatorname{Im}\Sigma^R(k)=0$, it supplies the thermal weight
of undamped poles. At finite $\eta$, it acts as a wide-band thermal bath
with damping rate $2\eta$~\cite{Kamenev2009,Stefanucci2013}.

Applying the same rotation to the second line of
Eq.~\eqref{eq:ggw-frequency-branch-closure} with $\widetilde{\mathbf V}=
v\mathbf 1$ ($V^K=0$ and $V^R=V^A=v$) yields the screening equations
with no boundary term:
\begin{align}
 W^{R/A}(q)&=v+vP^{R/A}(q)W^{R/A}(q),\notag\\
 W^{\pm\mp}(q)&=W^R(q)P^{\pm\mp}(q)W^A(q).
 \label{eq:app-keldysh-screening}
\end{align}
In particular, at $\nu=0$, Eq.~\eqref{eq:app-keldysh-screening} gives
$W^{\pm\mp}(\mathbf q,0)=W^R(\mathbf q,0)P^{\pm\mp}(\mathbf q,0)
W^A(\mathbf q,0)$ directly from the bubble
Eq.~\eqref{eq:ggw-frequency-branch-skeleton}, avoiding the
$0\times\infty$ indeterminacy of $n_B(\nu)A_W(q)$ in
Eq.~\eqref{eq:ggw-thermal-components}.

\subsection{Preservation of KMS in the GGW cycle}
\label{app:keldysh-kms-closure}

If $G$ satisfies $G^{-+}(k)=-e^{\beta\omega}G^{+-}(k)$, then the first
line of Eq.~\eqref{eq:ggw-frequency-branch-skeleton} gives
\begin{align}
 P_{ij}^{-+,ab}(q)
 &=-i\int_k\operatorname{tr}_s\!\Big[
  \sigma^a\bigl(-e^{\beta(\omega+\nu)}G_{ij}^{+-}(k+q)\bigr)\notag\\
 &\quad{}\times\sigma^b\bigl(-e^{-\beta\omega}G_{ji}^{-+}(k)\bigr)\Big]
  =e^{\beta\nu}P_{ij}^{+-,ab}(q).
 \label{eq:app-kms-bubble}
\end{align}
Equation~\eqref{eq:app-keldysh-screening} then implies
$W^{-+}(q)=e^{\beta\nu}W^{+-}(q)$ (and likewise for $W_{\mathrm c}$).
Substituting $G^{-+}(k-q)=-e^{\beta(\omega-\nu)}G^{+-}(k-q)$ and
$W_{\mathrm c}^{-+}(q)=e^{\beta\nu}W_{\mathrm c}^{+-}(q)$ into the
second line of Eq.~\eqref{eq:ggw-frequency-branch-skeleton} gives
$\Sigma_{\mathrm c}^{-+}(k)=-e^{\beta\omega}\Sigma_{\mathrm c}^{+-}(k)$.
Since both $G_0$ and $\Sigma$ obey the same fermionic KMS factor
$-e^{\beta\omega}$, Eq.~\eqref{eq:app-keldysh-dyson} ensures that the
updated $G$ obeys $G^{-+}(k)=-e^{\beta\omega}G^{+-}(k)$ identically
for any $\eta>0$.

\section{Derivation of the covariance GGW equations}
\label{app:covariant}

This appendix derives the real-time and frequency-space covariance GGW
equations in Sec.~\ref{subsec:covariant-ggw} on the contour
$C=C_+\cup C_-$.

\subsection{Probe coupling and real-time branch variations}
\label{app:covariant-inverse}

Adding $-\sum_\ell\sum_{\mathbf r}\phi_\ell(\mathbf r,z)c^\dagger(\mathbf r)
O_\ell c(\mathbf r)$ to the one-body Hamiltonian adds
\begin{equation}
 \delta S_\phi = \sum_\ell\int_C d3\,
 \phi_\ell(3)\sum_{\alpha,\alpha'}
 \psi_\alpha^*(3)[O_\ell]_{\alpha\alpha'}\psi_{\alpha'}(3)
 \label{eq:app-source-action}
\end{equation}
to the contour action, with $\phi_\ell^+$ and $\phi_\ell^-$ kept
independent during differentiation~\cite{Schwinger1961,Chou1985,Kamenev2009}. Thus
$G_{0,\phi}^{-1}(1,2)=G_0^{-1}(1,2)+\mathcal J_\phi(1,2)$ with
$\mathcal J_\phi(1,2)=\sum_\ell\phi_\ell(1)O_\ell\delta_C(1,2)$.
Using $\delta_C^{\kappa\lambda}(1,2)=S_{\kappa\lambda}\delta(1-2)=s_\kappa\delta_{\kappa\lambda}\delta(1-2)$,
the bare probe vertex is
\begin{align}
 \gamma_\ell^{\kappa\lambda;\zeta}(1,2;3)
 &=\left.\frac{\delta\mathcal J_\phi^{\kappa\lambda}(1,2)}
             {\delta\phi_\ell^\zeta(3)}\right|_{\phi=0}
 \notag\\
 &=s_\kappa\delta_{\kappa\lambda}\delta_{\kappa\zeta}\,O_\ell\delta(1-2)\delta(1-3).
 \label{eq:app-bare-vertex}
\end{align}
Under the two-leg Fourier transform~\eqref{eq:covariant-two-leg-fourier},
this gives $\gamma_\ell^{\kappa\lambda;\zeta}(k;Q)=s_\kappa\delta_{\kappa\lambda}\delta_{\kappa\zeta}O_\ell$
(with any intracell phase factors absorbed into $O_\ell$). Summing over
the source branch yields the physical bare vertex
$\gamma_\ell^{\kappa\lambda}=\sum_{\zeta=\pm}\gamma_\ell^{\kappa\lambda;\zeta}=S_{\kappa\lambda}O_\ell$. For
nonlocal one-body probes such as a Peierls-coupled vector
potential~\cite{Peierls1933},
$\gamma_\ell$ generalizes directly to $-\delta h_{0,\phi}/\delta\phi_\ell$.

Differentiating $M_\phi\circ M_\phi^{-1}=\delta_C$ at $\phi=0$ yields
$\Lambda_{M,\ell}=-M\circ\Gamma_{M,\ell}\circ M$. Expanding the contour
convolutions in branch components gives
\begin{align}
 \Lambda_{M,\ell}^{\kappa\lambda;\zeta}(1,2;3)
 &=-\sum_{\kappa',\lambda'=\pm}s_{\kappa'} s_{\lambda'}\int d4\,d5\,
   M^{\kappa\kappa'}(1,4)\notag\\[-2pt]
 &\quad{}\times\Gamma_{M,\ell}^{\kappa'\lambda';\zeta}(4,5;3)M^{\lambda'\lambda}(5,2),
 \label{eq:app-inverse-variation}
\end{align}
with matrix multiplication over spin or channel indices.
Differentiating $G_\phi^{-1}=G_0^{-1}+\mathcal J_\phi-
\Sigma_{\mathrm H,\phi}-\Sigma_{\mathrm F,\phi}-\Sigma_{\mathrm c,\phi}$
gives the first line of
Eq.~\eqref{eq:covariant-dyson-vertices}~\cite{BaymKadanoff1961,KadanoffBaym1962,Li2023}.

For the screened interaction $W_\phi=V+V\circ P_\phi\circ W_\phi$,
since $\delta V/\delta\phi_\ell^\zeta=0$, differentiating gives
$(\delta_C-V\circ P)\circ\Lambda_{W,\ell}=V\circ\Lambda_{P,\ell}\circ W$.
Left-multiplying by $(\delta_C-V\circ P)^{-1}$ and using
$(\delta_C-V\circ P)^{-1}\circ V=W$ yields the second line of
Eq.~\eqref{eq:covariant-dyson-vertices} without assuming $V$ or $P$ to
be invertible. On the interacting channel subspace where
$W^{-1}=V^{-1}-P$, this is equivalent to $\Gamma_{W,\ell}=-\Lambda_{P,\ell}$.

Suppressing $\ell$ below, applying the product rule to
Eqs.~\eqref{eq:ggw-contour-skeleton} and \eqref{eq:ggw-static} with
$n_\phi^\kappa(1)=-iG_\phi^{\kappa\kappa}(1,1^+)$ ($t_1^+=t_1+s_\kappa 0^+$) and
$\Lambda_n^{\kappa;\zeta}(1;3)=-i\Lambda_G^{\kappa\kappa;\zeta}(1,1^+;3)$ gives
\begin{align}
 \Lambda_P^{\kappa\lambda;\zeta,ab}(1,2;3)
 &=-i\operatorname{tr}_s\!\Big[
  \sigma^a\Lambda_G^{\kappa\lambda;\zeta}(1,2;3)\sigma^b G^{\lambda\kappa}(2,1)\notag\\
 &\quad{}+\sigma^a G^{\kappa\lambda}(1,2)\sigma^b\Lambda_G^{\lambda\kappa;\zeta}(2,1;3)\Big],
 \label{eq:app-rt-bubble}\\
 \Gamma_{\mathrm H}^{\kappa\lambda;\zeta}(1,2;3)
 &=S_{\kappa\lambda}\delta(1-2)\sum_a v_a\sigma^a
   \operatorname{tr}_s\!\left[\sigma^a\Lambda_n^{\kappa;\zeta}(1;3)\right],
 \label{eq:app-rt-static}\\
 \Gamma_{\mathrm{MT}}^{\kappa\lambda;\zeta}(1,2;3)
 &=-S_{\kappa\lambda}\delta(1-2)\sum_a v_a\sigma^a\Lambda_n^{\kappa;\zeta}(1;3)\sigma^a\notag\\
 &\quad{}+i\sum_{a,b}\sigma^a\Lambda_G^{\kappa\lambda;\zeta}(1,2;3)\sigma^b
  W_{\mathrm c}^{\kappa\lambda,ab}(1,2),\notag\\
 \Gamma_{\mathrm{AL}}^{\kappa\lambda;\zeta}(1,2;3)
 &=i\sum_{a,b}\sigma^a G^{\kappa\lambda}(1,2)\sigma^b
  \Lambda_W^{\kappa\lambda;\zeta,ab}(1,2;3),
 \label{eq:app-rt-se}
\end{align}
where $\Lambda_{W_{\mathrm c}}=\Lambda_W$.

\subsection{Frequency-space routing and variable shifts}
\label{app:covariant-frequency}

In the translationally invariant equilibrium background, substituting
the Fourier representations into Eq.~\eqref{eq:app-inverse-variation}
for $\Lambda_G$ gives
\begin{align}
 \Lambda_{G,ij}^{\kappa\lambda;\zeta}(1,2;3)
 &=-\sum_{\kappa',\lambda'=\pm}s_{\kappa'} s_{\lambda'}\sum_{m,n}\int d4\,d5
   \int_{k_1,k_2,k',Q}\notag\\
 &\quad{}\times G_{im}^{\kappa\kappa'}(k_1)\Gamma_{G,mn}^{\kappa'\lambda';\zeta}(k';Q)
   G_{nj}^{\lambda'\lambda}(k_2)\notag\\
 &\quad{}\times e^{ik_1\cdot(x_1-x_4)}
   e^{ik'\cdot(x_4-x_5)+iQ\cdot(x_4-x_3)}\notag\\
 &\quad{}\times e^{ik_2\cdot(x_5-x_2)}.
 \label{eq:app-dyson-ft}
\end{align}
Integrating over $x_4,x_5$ enforces $k_1=k'+Q$ and $k_2=k'$,
yielding the first line of Eq.~\eqref{eq:covariant-frequency-dyson};
the same steps applied to the second line of
Eq.~\eqref{eq:covariant-dyson-vertices} yield the second line.

For Eq.~\eqref{eq:app-rt-bubble}, matching the target phase
$e^{iq\cdot(x_1-x_2)+iQ\cdot(x_1-x_3)}$ of
$\Lambda_{P,ij}^{\kappa\lambda;\zeta,ab}(q;Q)$ gives
\begin{align}
 \Lambda_{G,ij}^{\kappa\lambda;\zeta}(1,2;3)G_{ji}^{\lambda\kappa}(2,1)
 &\propto e^{i(k_1-k_2)\cdot(x_1-x_2)+iQ\cdot(x_1-x_3)},
 \notag\\
 G_{ij}^{\kappa\lambda}(1,2)\Lambda_{G,ji}^{\lambda\kappa;\zeta}(2,1;3)
 &\propto e^{i(k_1-k_2-Q)\cdot(x_1-x_2)+iQ\cdot(x_1-x_3)}.
 \label{eq:app-bubble-routing}
\end{align}
Setting $k_2=k$ fixes $k_1=k+q$ in the first line and
$k_1=k+q+Q$ in the second, yielding
Eq.~\eqref{eq:covariant-frequency-bubble}.

For the dynamical terms in Eq.~\eqref{eq:app-rt-se}, both
$\Lambda_{G,ij}^{\kappa\lambda;\zeta}(1,2;3)W_{\mathrm c,ij}^{\kappa\lambda,ab}(1,2)$
and
$G_{ij}^{\kappa\lambda}(1,2)\Lambda_{W,ij}^{\kappa\lambda;\zeta,ab}(1,2;3)$
carry the phase $e^{i(k'+q)\cdot(x_1-x_2)+iQ\cdot(x_1-x_3)}$; setting
$k'=k-q$ yields the MT and AL convolutions in
Eq.~\eqref{eq:covariant-frequency-self-energy}. Setting
$x_2=(\mathbf R_1,t_1+s_\kappa 0^+)$ in
Eq.~\eqref{eq:covariant-two-leg-fourier} gives the phase
$e^{iQ\cdot(x_1-x_3)}e^{is_\kappa\omega 0^+}$ in $\Lambda_{n,ii}^{\kappa;\zeta}(1;3)$,
yielding Eq.~\eqref{eq:covariant-frequency-static} and the static term
in Eq.~\eqref{eq:covariant-frequency-self-energy}.

\subsection{Physical-source readout and free-fermion check}
\label{app:covariant-readout}

For a physical perturbation $\phi_\ell^+=\phi_\ell^-=\phi_\ell$, the
chain rule gives
$\delta/\delta\phi_\ell(3)=\sum_{\zeta=\pm}\delta/\delta\phi_\ell^\zeta(3)$.
Differentiating $\langle\hat O_{\ell'}(1)\rangle_\phi=
-i\operatorname{tr}_s[O_{\ell'}G_\phi^{+-}(1,1)]$ for a local,
source-independent $O_{\ell'}$ gives
\begin{equation}
 \chi^R_{\ell'\ell}(1,3)
 =-i\sum_{\zeta=\pm}\operatorname{tr}_s\!\left[
 O_{\ell'}\Lambda_{G,\ell}^{+-;\zeta}(1,1;3)\right],
 \label{eq:app-rt-readout}
\end{equation}
whose Fourier transform is
Eq.~\eqref{eq:covariant-frequency-response}~\cite{Kubo1957,Kamenev2009}.

As a sign and causality check, in the non-interacting limit
($\Sigma=0$, $G=G_0$), we have
$\Gamma_{G,\ell}^{\kappa'\lambda';\zeta}(k;Q)=s_{\kappa'}\delta_{\kappa'\lambda'}\delta_{\kappa'\zeta}O_\ell$.
Equation~\eqref{eq:covariant-frequency-dyson} gives
$\Lambda_{G,\ell}^{\kappa\lambda;\zeta}(k;Q)=-s_\zeta G_0^{\kappa\zeta}(k+Q)O_\ell G_0^{\zeta\lambda}(k)$
(since $s_\zeta^3=s_\zeta$). Summing the $+-$ component over $\zeta=\pm$ and using
Eq.~\eqref{eq:ggw-branch-spectral} gives
\begin{align}
 \sum_{\zeta=\pm}\Lambda_{G,\ell}^{+-;\zeta}(k;Q)
 &=-G_0^{++}(k+Q)O_\ell G_0^{+-}(k)\notag\\
 &\quad{}+G_0^{+-}(k+Q)O_\ell G_0^{--}(k)\notag\\
 &=-G_0^R(k+Q)O_\ell G_0^{+-}(k)\notag\\
 &\quad{}-G_0^{+-}(k+Q)O_\ell G_0^A(k).
 \label{eq:app-free-check}
\end{align}
Substituting Eq.~\eqref{eq:app-free-check} into
Eq.~\eqref{eq:covariant-frequency-response} recovers the standard
retarded Lindhard susceptibility for the coupling
$-\phi_\ell c^\dagger O_\ell c$~\cite{KadanoffBaym1962,Stefanucci2013},
\begin{align}
 \chi_{\ell'\ell}^{R,0}(Q)
 &=i\int_k\operatorname{tr}\!\Big[
   O_{\ell'}G_0^R(k+Q)O_\ell G_0^{+-}(k)\notag\\
 &\quad{}+O_{\ell'}G_0^{+-}(k+Q)O_\ell G_0^A(k)\Big].
 \label{eq:app-lindhard}
\end{align}

\section{Real-frequency \texorpdfstring{$U(1)$}{U(1)} and \texorpdfstring{$\mathrm{SU}(2)$}{SU(2)} Ward--Takahashi identities and finite-\texorpdfstring{$\eta$}{eta} details}
\label{app:wti}

This appendix derives the unified finite-$\eta$ real-frequency $U(1)$
charge and $\mathrm{SU}(2)$ spin WTIs tested in
Sec.~\ref{subsec:para-wti}, proves gauge covariance of the spin-GW
self-energy without symmetry assumptions, and summarizes the numerical
discretization, transverse-$S^+$ check, and grid-sensitivity tests.

\subsection{Gauge covariance and finite-\texorpdfstring{$\eta$}{eta} Ward--Takahashi identities}
\label{app:wti-derivation}

We normalize the charge and spin operators uniformly as
$S_i^a=c_i^\dagger\sigma^a c_i$ ($a\in\{0,x,y,z\}$, without $1/2$). Assigning an orientation $b=(j\to i)$
to each hopping bond (counted once per bond, with signed hopping matrix
element $t_{ij}=t_\delta$ in $\widehat H$, e.g., $t_\delta=-t$ for
nearest-neighbor hopping, bond vector
$\boldsymbol\delta=\mathbf r_i-\mathbf r_j$, and midpoint
$\mathbf r_b=(\mathbf r_i+\mathbf r_j)/2$), we couple the
grand-canonical Hubbard Hamiltonian
$\widehat H_\mu=\widehat H-\mu\widehat N$ to site potentials
$\varphi_i=\sum_{a}\varphi_i^a\sigma^a$ and Peierls bond gauge
fields~\cite{Peierls1933} $A_b=\sum_{a}A_b^a\sigma^a$
[$a\in\{0,x,y,z\}$, collectively denoted $\mathcal A=(\varphi,A)$]:
\begin{align}
 \widehat H_\mu[\mathcal A](t)
 &=U\sum_i n_{i\uparrow}n_{i\downarrow}-\mu\widehat N
   +\sum_i c_i^\dagger\varphi_i(t)c_i\notag\\
 &\quad{}+\sum_{b=(j\to i)}
   \bigl[t_{ij}\,c_i^\dagger e^{iA_b(t)}c_j+\mathrm{H.c.}\bigr].
 \label{eq:app-wti-ham}
\end{align}
Relative to the general probe convention $-\phi c^\dagger O c$ in
Sec.~\ref{subsec:covariant-ggw} and Appendix~\ref{app:covariant}, the
gauge scalar/spin potentials satisfy $\varphi^a=-\phi^a$.

Because the on-site interaction $U\sum_i n_{i\uparrow}n_{i\downarrow}$
is a $U(1)\times\mathrm{SU}(2)$ singlet, it is invariant under local
unitary rotations
\begin{equation}
 \widehat V_\theta(t)=\exp\!\Bigl(i\sum_i c_i^\dagger\Theta_i(t)c_i\Bigr),
 \qquad
 u_i(t)=e^{i\Theta_i(t)},
 \label{eq:app-wti-unitary}
\end{equation}
with Hermitian generator
$\Theta_i(t)=\sum_{a=0,x,y,z}\theta_i^a(t)\sigma^a$ and real parameters
$\theta_i^a(t)\to 0$ as $t\to\pm\infty$. Around zero background source
($\mathcal A=0$), the non-Abelian commutator $[A_b,\Theta]$ is second order and
does not enter linear response; to first order in $\theta$, the
transformed sources satisfy
\begin{equation}
 \delta\varphi_i=-\partial_t\Theta_i,
 \qquad
 \delta A_b=\Theta_i-\Theta_j,
 \label{eq:app-wti-linear-gauge}
\end{equation}
so that
$\widehat H_\mu[\mathcal A^\theta]=\widehat V_\theta\widehat H_\mu[\mathcal A]\widehat V_\theta^\dagger+i(\partial_t\widehat V_\theta)\widehat V_\theta^\dagger$.
Hence the exact contour Green's function $G$ and its contour inverse
$K=G^{-1}$ ($K\circ G=G\circ K=\delta_C\mathbf 1$) transform covariantly
as $F[\mathcal A^\theta](1,2)=u(1)F[\mathcal A](1,2)u^\dagger(2)$. On a
general background, expanding to first order gives the real-space
variation below; on a translationally invariant equilibrium background
with equal physical sources on both branches
($\mathcal A^+=\mathcal A^-=\mathcal A$), taking a single Fourier
component $\Theta_i(t)=\theta_Q e^{i(\mathbf Q\cdot\mathbf r_i-\Omega t)}\sigma^a$
($a\in\{0,x,y,z\}$, with adiabatic switching implied) in the
two-leg Fourier convention~\eqref{eq:covariant-two-leg-fourier}
yields~\cite{Ward1950,Takahashi1957,BaymKadanoff1961,Krien2017}
\begin{align}
 \delta F(1,2)&=i\bigl[\Theta(1)F(1,2)-F(1,2)\Theta(2)\bigr],\notag\\
 \frac{\delta F(k+Q,k)}{i\theta_Q}&=\sigma^a F(k)-F(k+Q)\sigma^a,
 \quad F\in\{G,K\}.
 \label{eq:app-wti-first-order}
\end{align}
From Eq.~\eqref{eq:app-wti-linear-gauge} and
$\mathbf r_{i,j}=\mathbf r_b\pm\boldsymbol\delta/2$, the transformed
sources are
$\delta\varphi_i^a(t)=i\Omega\theta_Q e^{i(\mathbf Q\cdot\mathbf r_i-\Omega t)}$
and
$\delta A_b^a(t)=i\widehat Q_\delta\theta_Q e^{i(\mathbf Q\cdot\mathbf r_b-\Omega t)}$,
with $\widehat Q_\delta=2\sin(\mathbf Q\cdot\boldsymbol\delta/2)$.
Denoting summation over the source branch by an overbar,
$\overline\Gamma_{G,\ell}^{\kappa\lambda}=\sum_{\zeta=\pm}\Gamma_{G,\ell}^{\kappa\lambda;\zeta}$ and
$\overline\Lambda_{G,\ell}^{\kappa\lambda}=\sum_{\zeta=\pm}\Lambda_{G,\ell}^{\kappa\lambda;\zeta}$
(with no extra $s_\zeta$ factor since the bare vertex~\eqref{eq:app-bare-vertex}
already carries the contour sign), expanding $\delta K$ and $\delta G$
by the chain rule directly yields the four-block contour WTIs
Eqs.~\eqref{eq:real-wti-contracted} and \eqref{eq:real-wti-targets} in
Sec.~\ref{subsec:para-wti}. In
particular, the bare scalar and Peierls bond vertices
$\overline\Gamma_{0,\varphi^a}=-S\sigma^a$ and
$\overline\Gamma_{0,A_\delta^a}=-2t_\delta\sin[(\mathbf k+\mathbf Q/2)\cdot\boldsymbol\delta]S\sigma^a$
contract via
$\sum_\delta\widehat Q_\delta(-2t_\delta\sin[(\mathbf k+\mathbf Q/2)\cdot\boldsymbol\delta])
=\sum_\delta 2t_\delta[\cos((\mathbf k+\mathbf Q)\cdot\boldsymbol\delta)-\cos(\mathbf k\cdot\boldsymbol\delta)]
=\varepsilon_{\mathbf k+\mathbf Q}-\varepsilon_{\mathbf k}$ to give
$(-\Omega+\varepsilon_{\mathbf k+\mathbf Q}-\varepsilon_{\mathbf k})S\sigma^a$.

At finite numerical broadening $\eta>0$, Eqs.~\eqref{eq:ggw-branch-spectral}--\eqref{eq:ggw-free-input}
and the statistical boundary term Eq.~\eqref{eq:app-boundary-term} give
$G_0^{R/A}=(x\pm i\eta)^{-1}$ ($x=\omega+\mu-\varepsilon_{\mathbf k}$)
and $G_0^{+-}=2i\eta f_\beta(\omega)G_0^R G_0^A$. Forming the contour
inverse $K_0=S(G_{0,\mathrm{mat}})^{-1}S$ in the $(+,-)$ basis yields
\begin{align}
 K_0(k)&=\bigl[xS+B_\eta(\omega)\bigr]\sigma^0,\notag\\
 B_\eta(\omega)
 &=i\eta\begin{pmatrix}1 & 0\\ 2 & 1\end{pmatrix}
  -2i\eta f_\beta(\omega)J,
 \qquad
 J=\begin{pmatrix}1 & 1\\ 1 & 1\end{pmatrix},
 \label{eq:app-wti-k0}
\end{align}
which satisfies $K_0 S G_0=G_0 S K_0=S\sigma^0$. Viewing
$K=K[\mathcal A,B_\eta]$ as a functional of both $\mathcal A$ and $B_\eta$, the
self-consistent Dyson equations are covariant under the \emph{joint}
transformation $K[\mathcal A^\theta,B_\eta^\theta]=u K[\mathcal A,B_\eta]u^\dagger$ with
$B_\eta^\theta=u B_\eta u^\dagger$. Taking the first variation gives
\begin{equation}
 \delta_\theta K
 =\left.\frac{\delta K}{\delta\mathcal A}\right|_{B_\eta}\!\cdot\delta_\theta\mathcal A
  +\left.\frac{\delta K}{\delta B_\eta}\right|_{\mathcal A}\!\cdot\delta_\theta B_\eta
 =i[\Theta,K].
 \label{eq:app-wti-chain}
\end{equation}
In $\sigma^a K_0(k)-K_0(k+Q)\sigma^a$, the frequency-independent first term of
$B_\eta(\omega)$ cancels, whereas the Fermi-function term adds the
extra bare drive $-2i\eta[f_\beta(\omega)-f_\beta(\omega+\Omega)]J\sigma^a$,
reproducing Eq.~\eqref{eq:real-wti-completed-bare}. This term enters as
part of the bare drive of the full interacting covariance equations and
undergoes the same self-energy feedback (it cannot simply be added
externally to the fixed-kernel solution). Defining the resulting
interacting vertex response by
$\overline\Gamma_{G,B_\eta}^{a,\mathrm{WT}}
\equiv (i\theta_Q)^{-1}(\delta K/\delta B_\eta)|_{\mathcal A}\cdot\delta_\theta B_\eta$,
Eq.~\eqref{eq:app-wti-chain} takes the completed form
\begin{align}
 &\overline\Gamma_{\mathrm{WT}}^{a,\mathrm{completed},\kappa\lambda}(k;Q)\notag\\
 &\quad=\Omega\,\overline\Gamma_{G,\varphi^a}^{\kappa\lambda}(k;Q)
  +\sum_\delta\widehat Q_\delta\,\overline\Gamma_{G,A_\delta^a}^{\kappa\lambda}(k;Q)\notag\\
 &\qquad{}+\overline\Gamma_{G,B_\eta}^{a,\mathrm{WT},\kappa\lambda}(k;Q)\notag\\
 &\quad=\sigma^a[G^{-1}]^{\kappa\lambda}(k)-[G^{-1}]^{\kappa\lambda}(k+Q)\sigma^a,
 \label{eq:app-wti-completed}
\end{align}
leaving the right-hand sides of Eq.~\eqref{eq:real-wti-targets}
unchanged. Holding $B_\eta$ fixed omits this $O(\eta)$ bare drive at
$\Omega\neq 0$ (producing a finite violation even at $U=0$), while at
$\Omega=0$ the Fermi-function difference vanishes and both prescriptions
coincide.

\subsection{Gauge covariance of the spin-GW self-energy}
\label{app:wti-al}

We now verify that the pure-gauge tangent vector
$\delta G(1,2)=i[\Theta(1)G(1,2)-G(1,2)\Theta(2)]$ satisfies the full
linearized spin-GW Dyson equations at $\alpha=0$ ($v_0=0$,
$v_{x,y,z}=-U/3$)~\cite{Sun2021,Li2023,Xiao2026}, without assuming
paramagnetism, spin diagonality, or translational invariance. We work
directly from Eqs.~\eqref{eq:ggw-contour-dyson}--\eqref{eq:ggw-static}
on space-contour coordinates $1=(\mathbf r_1,z_1)$, with arbitrary
$2\times 2$ spin matrices $G(1,2)$ and $3\times 3$ spin-channel
matrices $P^{ab}(1,2),W^{ab}(1,2)$ ($a,b\in\{x,y,z\}$,
$\epsilon^{xyz}=+1$).

Unlike Eq.~\eqref{eq:covariant-frequency-self-energy} and
Appendix~\ref{app:covariant}, where the static Fock variation is
grouped with the MT vertex, here it is convenient to combine the static
Hartree and Fock terms into a single local self-energy
$\Sigma_{\mathrm{loc}}=\Sigma_{\mathrm H}+\Sigma_{\mathrm F}$ and
denote the dynamical correlation-self-energy MT variation by
$\delta\Sigma_{\mathrm{MT}}^{\mathrm{dyn}}$. Applying the Pauli
completeness identity to Eq.~\eqref{eq:ggw-static} at $v_0=0$,
$v_{x,y,z}=-U/3$ yields
\begin{align}
 \Sigma_{\mathrm{loc}}(1)
 &=U\bigl[(\operatorname{tr}_s n(1))\sigma^0-n(1)\bigr],\notag\\
 \delta\Sigma_{\mathrm{loc}}(1)
 &=i\bigl[\Theta(1),\Sigma_{\mathrm{loc}}(1)\bigr],
 \label{eq:app-wti-gen-loc}
\end{align}
where the second line follows directly from
$\delta n(1)=i[\Theta(1),n(1)]$ and $\operatorname{tr}_s\delta n=0$.

On the three-dimensional spin subspace, define the infinitesimal
adjoint generator $L(1)$ by
\begin{align}
 i[\sigma^a,\Theta(1)]&=\sum_{b=x,y,z}L_{ab}(1)\sigma^b,\notag\\
 L_{ab}(1)&=2\sum_{d=x,y,z}\theta^d(1)\epsilon^{dab},
 \label{eq:app-wti-gen-L}
\end{align}
which is antisymmetric, $L^{\mathsf T}(1)=-L(1)$, and therefore also
satisfies $\sum_a L_{ab}(1)\sigma^a=i[\Theta(1),\sigma^b]$. Substituting
$\delta G(1,2)=i[\Theta_1 G_{12}-G_{12}\Theta_2]$ into the variation of
$P^{ab}(1,2)$ in Eq.~\eqref{eq:ggw-contour-skeleton} and applying
cyclicity of the spin trace gives
\begin{align}
 \delta P^{ab}(1,2)
 &=\operatorname{tr}_s\!\bigl(
   [\sigma^a,\Theta_1]G_{12}\sigma^b G_{21}
  +\sigma^a G_{12}[\sigma^b,\Theta_2]G_{21}\bigr)\notag\\
 &=\bigl[L(1)P(1,2)-P(1,2)L(2)\bigr]_{ab}.
 \label{eq:app-wti-gen-dP}
\end{align}
On the three-dimensional spin interaction subspace where
$V^{ab}(1,2)=-(U/3)\delta_{ab}\delta_C(1,2)$ and $W^{-1}=V^{-1}-P$, the
locality and spin isotropy of $V$ guarantee $[\mathcal L,V]=0$ (and
$[\mathcal L,V^{-1}]=0$) for the local multiplication operator
$\mathcal L$. Consequently $[\mathcal L,W^{-1}]=-\delta P$, and
\begin{align}
 \delta W
 &=W\circ\delta P\circ W
  =-W\circ[\mathcal L,W^{-1}]\circ W\notag\\
 &=[\mathcal L,W]
  =[\mathcal L,W_{\mathrm c}],
 \label{eq:app-wti-gen-dW}
\end{align}
i.e., $\delta W(1,2)=L(1)W_{\mathrm c}(1,2)-W_{\mathrm c}(1,2)L(2)$.
The last equality holds distributionally because
$[L(1)-L(2)]\delta_C(1,2)=0$, while all four blocks ($VV$,
$V W_{\mathrm c}$, $W_{\mathrm c}V$, and $W_{\mathrm c}W_{\mathrm c}$)
of $W\circ\delta P\circ W$ are required in general to recover
Eq.~\eqref{eq:app-wti-gen-dW}.

Separating the variation of
$\Sigma_{\mathrm c}(1,2)=i\sum_{a,b}\sigma^a G(1,2)\sigma^b W_{\mathrm c}^{ab}(1,2)$
into dynamical MT and AL parts (with $\delta W_{\mathrm c}=\delta W$,
$G_{12}=G(1,2)$, and $W_{\mathrm c,12}^{ab}=W_{\mathrm c}^{ab}(1,2)$)
yields
\begin{align}
 \delta\Sigma_{\mathrm{MT}}^{\mathrm{dyn}}
 &=i\sum_{a,b}\sigma^a(\delta G_{12})\sigma^b W_{\mathrm c,12}^{ab}\notag\\
 &=-\sum_{a,b}\sigma^a(\Theta_1 G_{12}-G_{12}\Theta_2)\sigma^b W_{\mathrm c,12}^{ab},
 \label{eq:app-wti-gen-mt}
\end{align}
and, using Eq.~\eqref{eq:app-wti-gen-dW} together with
$\sum_a L_{ab}(1)\sigma^a=i[\Theta_1,\sigma^b]$ and
$-L_2=L_2^{\mathsf T}$,
\begin{align}
 \delta\Sigma_{\mathrm{AL}}
 &=i\sum_{a,b}\sigma^a G_{12}\sigma^b\,\delta W_{12}^{ab}\notag\\
 &=-\sum_{a,b}\bigl([\Theta_1,\sigma^a]G_{12}\sigma^b
   +\sigma^a G_{12}[\Theta_2,\sigma^b]\bigr)W_{\mathrm c,12}^{ab}.
 \label{eq:app-wti-gen-al}
\end{align}
Adding Eqs.~\eqref{eq:app-wti-gen-mt} and \eqref{eq:app-wti-gen-al}
cancels the $\sigma^a\Theta_1$ and $\Theta_2\sigma^b$ terms identically,
leaving
\begin{align}
 \delta\Sigma_{\mathrm{MT}}^{\mathrm{dyn}}+\delta\Sigma_{\mathrm{AL}}
 &=-\sum_{a,b}\bigl(\Theta_1\sigma^a G_{12}\sigma^b
   -\sigma^a G_{12}\sigma^b\Theta_2\bigr)W_{\mathrm c,12}^{ab}\notag\\
 &=i\bigl(\Theta_1\Sigma_{\mathrm c}-\Sigma_{\mathrm c}\Theta_2\bigr).
 \label{eq:app-wti-gen-sum}
\end{align}
Combining Eqs.~\eqref{eq:app-wti-gen-loc} and \eqref{eq:app-wti-gen-sum}
shows that the full self-energy satisfies
$\delta\Sigma(1,2)=i[\Theta(1)\Sigma(1,2)-\Sigma(1,2)\Theta(2)]$~\cite{BaymKadanoff1961,Baym1962,Li2023}.
Since equal-branch physical transformations commute with the contour
metric $S$, any covariant bare inverse obeying
$\delta K_0=i[\Theta,K_0]$ (including the completed finite-$\eta$
bare drive of Eq.~\eqref{eq:real-wti-completed-bare}) closes the linearized
Dyson equation: $\delta K=\delta K_0-\delta\Sigma=i[\Theta,K]$ and
$\delta G=-G\circ\delta K\circ G=i[\Theta,G]$. On a translationally
invariant background, applying Eq.~\eqref{eq:app-wti-first-order}
directly yields the four-block momentum--frequency WTIs
Eqs.~\eqref{eq:real-wti-contracted} and \eqref{eq:real-wti-targets}.

This derivation immediately explains the contrast between the $U(1)$
and $\mathrm{SU}(2)$ channels in Sec.~\ref{subsec:para-wti}. Along a
$U(1)$ pure-gauge direction ($\Theta=\theta^0\sigma^0$), $L=0$, so
$\delta P=\delta W=\delta\Sigma_{\mathrm{AL}}=0$ identically for
arbitrary $G$ and $P$; consequently, the BSE truncation (retaining
Hartree, static Fock, and dynamical MT while dropping $\delta W$) still
satisfies the $U(1)$ charge WTI whenever a gauge-covariant bare inverse
is used (including the completed finite-$\eta$ prescription). Under a local $\mathrm{SU}(2)$ spin
rotation, $L\neq 0$ and $\delta\Sigma_{\mathrm{AL}}$ is generally
nonzero, canceling the non-Abelian commutators missed by
$\delta\Sigma_{\mathrm{MT}}^{\mathrm{dyn}}$. Note that the vanishing of
$\delta\Sigma_{\mathrm{AL}}$ in the $U(1)$ pure-gauge direction is
specific to that gauge contraction and does not imply that AL terms
vanish in general charge responses.

\subsection{Discretization, transverse verification, and grid sensitivity}
\label{app:wti-numerics}

\begin{table*}[tbp]
 \caption{Grid and frequency-window sensitivity of the completed $U(1)$
 charge and $\mathrm{SU}(2)$ spin covariance WTI residuals
 ($\max|\Delta\overline\Lambda_{\mathrm{WT}}|$ and
 $\max|\Delta\overline\Gamma_{\mathrm{WT}}|$) at $\beta=5$,
 $\eta=0.0025$, and $\mathbf Q=(\pi/3,0)$, evaluated over all four
 contour blocks, all lattice momenta, and $|\omega|,|\omega+\Omega|\le 6$.}
 \label{tab:wti-sensitivity}
 \begin{ruledtabular}
 \begin{tabular}{lccccccc}
  & & \multicolumn{3}{c}{$U(1)$ charge} & \multicolumn{3}{c}{$\mathrm{SU}(2)$ spin} \\
  \cline{3-5}\cline{6-8}
  Cut/$N_\omega$ & $\Delta\omega$ & $\Omega=0.5$ & $\Omega=2.0$ & $\Omega=4.0$ & $\Omega=0.5$ & $\Omega=1.0$ & $\Omega=2.0$ \\
  \hline
  \multicolumn{8}{c}{$\max|\Delta\overline\Lambda_{\mathrm{WT}}|$} \\
  $\pm 64/4096$ & $1/32$ & $1.884\times 10^{-7}$ & $1.654\times 10^{-6}$ & $4.346\times 10^{-7}$ & $3.720\times 10^{-7}$ & $6.339\times 10^{-7}$ & $3.726\times 10^{-7}$ \\
  $\pm 64/8192$ & $1/64$ & $1.887\times 10^{-7}$ & $1.654\times 10^{-6}$ & $4.349\times 10^{-7}$ & $3.737\times 10^{-7}$ & $6.372\times 10^{-7}$ & $3.723\times 10^{-7}$ \\
  $\pm 80/5120$ & $1/32$ & $9.413\times 10^{-8}$ & $8.245\times 10^{-7}$ & $2.156\times 10^{-7}$ & $2.050\times 10^{-7}$ & $3.501\times 10^{-7}$ & $2.068\times 10^{-7}$ \\
  \hline
  \multicolumn{8}{c}{$\max|\Delta\overline\Gamma_{\mathrm{WT}}|$} \\
  $\pm 64/4096$ & $1/32$ & $8.413\times 10^{-9}$ & $1.317\times 10^{-7}$ & $1.494\times 10^{-7}$ & $1.507\times 10^{-8}$ & $2.485\times 10^{-8}$ & $2.739\times 10^{-8}$ \\
  $\pm 64/8192$ & $1/64$ & $8.417\times 10^{-9}$ & $1.317\times 10^{-7}$ & $1.494\times 10^{-7}$ & $1.507\times 10^{-8}$ & $2.485\times 10^{-8}$ & $2.739\times 10^{-8}$ \\
  $\pm 80/5120$ & $1/32$ & $4.190\times 10^{-9}$ & $6.565\times 10^{-8}$ & $7.395\times 10^{-8}$ & $8.281\times 10^{-9}$ & $1.367\times 10^{-8}$ & $1.522\times 10^{-8}$ \\
 \end{tabular}
 \end{ruledtabular}
\end{table*}

All charge and spin WTI tests in Sec.~\ref{subsec:para-wti} use
zero-padded FFTs on the matched frequency window $\omega\in[-64,64]$,
with static Hartree--Fock tails retained outside the window. At each
$(\beta,\eta)$, the same converged spin-GW solution is shared across all
response schemes: full covariance includes Hartree, static Fock,
dynamical MT ($W_{\mathrm c}=W-V$), and AL ($G\,\delta W$) terms; BSE
retains Hartree, static Fock, and dynamical MT while dropping the
$\delta W$ (AL) term; and RPA keeps only the bare vertex and Hartree
feedback, so charge RPA reduces to the dressed bubble. Across both axial
$\mathbf Q=(\pi/3,0)$ and off-axis $\mathbf Q=(\pi/2,\pi/4)$ transfers,
the relative residuals of all linear solves are below $10^{-12}$, and
off-axis transfers reproduce the same behavior shown in
Fig.~\ref{fig:para-wti}. To check $\mathrm{SU}(2)$ rotational
equivalence beyond the longitudinal $S^z$ channel, we also solved the
transverse spin WTI for the generator $\sigma^+=(\sigma^x+i\sigma^y)/2$
($S_i^+=c_i^\dagger\sigma^+ c_i$)---formed as a linear combination of
the $a=x$ and $a=y$ channels---directly in the $\uparrow\downarrow$
sector at $\beta=3,5$, $\eta=0.0025$, $\mathbf Q=(\pi/3,0)$, and
$\Omega=0.5,1$ using the completed prescription across full covariance,
BSE, and RPA. Pointwise comparisons at nine fixed internal
$(k_x,k_y,\omega)$ coordinates in each of the four contour blocks, as
well as the global maximum residuals, agree with the longitudinal $S^z$
results to machine precision ($\sim 10^{-15}$).

Table~\ref{tab:wti-sensitivity} summarizes the grid and window
sensitivity of the completed covariance residuals at $\beta=5$,
$\eta=0.0025$, and $\mathbf Q=(\pi/3,0)$, with the spin-GW solution
reconverged on each grid. Halving $\Delta\omega$ at fixed window
$\pm 64$ leaves the residuals almost unchanged, whereas widening the
window to $\pm 80$ at fixed $\Delta\omega$ cuts them roughly in half.
Thus, finite frequency-window truncation dominates the remaining
finite-$\eta$ residual of completed covariance at finite $\Omega$ on
the $\pm 64$ mesh.

\section{Real-frequency antiferromagnetic solution and symmetrization}
\label{app:af}

In the two-dimensional (2D) Hubbard model, the Mermin--Wagner
theorem~\cite{Mermin1966}
forbids continuous $\mathrm{SU}(2)$ spin-symmetry breaking at any
finite temperature. However, self-consistent many-body approximations
such as spin-GW still develop a low-temperature zero-field
symmetry-broken antiferromagnetic (AF) branch, known as a pseudo phase
transition. Following the imaginary-frequency symmetrization scheme of
Ref.~\cite{Xiao2026}, physical single-particle quantities are computed
in two steps. First, we solve the self-consistent spin-GW equations in
the collinear AF broken state on a two-sublattice ($A$--$B$) lattice.
Second, we average over the $\mathrm{SU}(2)$ group to restore both
spin-rotation and lattice translational invariance. Here we perform
this procedure directly on the real-frequency axis for the one-body
Green's function, without computing two-body correlation functions in
the AF branch. We benchmark the symmetrized antinodal and nodal spectra
against independent imaginary-time calculations at $\beta=8,12,16$,
without determining a transition temperature or comparing free energies.

\begin{figure*}[tbp]
  \centering
  \includegraphics[width=0.88\textwidth]{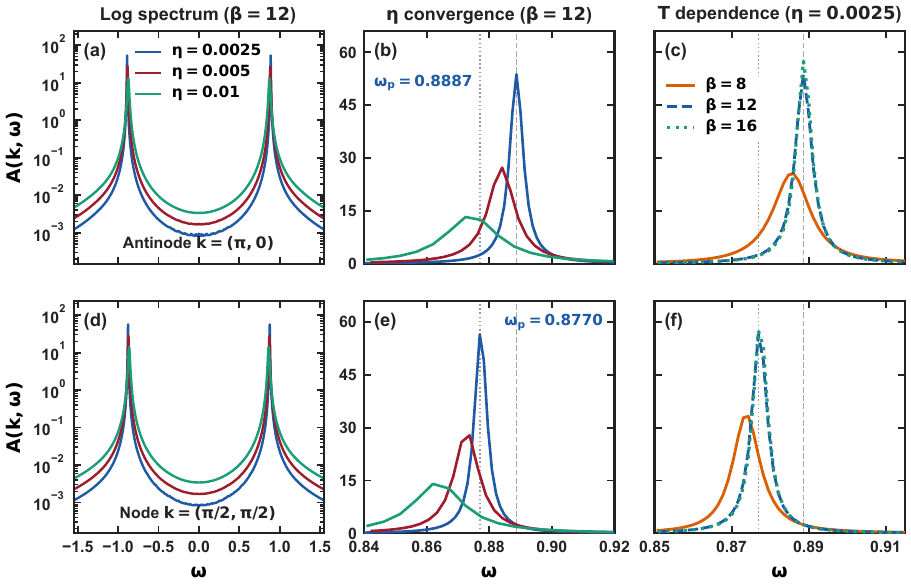}
  \caption{Symmetrized real-frequency spin-GW spectral functions
  $A(\mathbf k,\omega)$ from the zero-field AF branch at $L=24$, $U=4$,
  $\mu=2$, $t'=0$, and $\alpha=0$. Top row [(a)--(c)]: antinode
  $\mathbf k=(\pi,0)$; bottom row [(d)--(f)]: node
  $\mathbf k=(\pi/2,\pi/2)$. (a),(d)~Log-scale spectra at $\beta=12$ for
  $\eta=0.0025, 0.005$, and $0.01$. (b),(e)~Zoom of the positive-frequency peak at
  $\beta=12$; vertical lines mark the $\eta=0.0025$ peak positions at
  the antinode ($\omega_p=0.8887$) and node ($\omega_p=0.8770$).
  (c),(f)~Temperature dependence of the positive-frequency peak at
  $\eta=0.0025$ for $\beta=8, 12$, and $16$. All curves show raw grid
  data without smoothing.}
  \label{fig:af-spectra}
\end{figure*}

\subsection{Two-sublattice real-frequency AF solution and \texorpdfstring{$\mathrm{SU}(2)$}{SU(2)} symmetrization}
\label{app:af-formulation}

We study the same $L=24$, $t=1$, $t'=0$, $U=4$, $\mu=2$ square-lattice
Hubbard model with the pure-spin decomposition $\alpha=0$ ($v_0=0$,
$v_{x,y,z}=-U/3$)~\cite{Sun2021,Xiao2026} as in Sec.~\ref{subsec:para-benchmarks}. To describe
collinear N\'eel order at $\mathbf Q=(\pi,\pi)$, we split the square
lattice into two sublattices $l\in\{A,B\}$ with primitive vectors
$\mathbf a_1=2\mathbf a_x$, $\mathbf a_2=\mathbf a_x+\mathbf a_y$ and
intracell offsets $\mathbf u_A=\mathbf 0$, $\mathbf u_B=\mathbf a_x$.
Each site is written as $\mathbf x=\mathbf R+\mathbf u_l$. Using the
Pauli-matrix normalization of Sec.~\ref{sec:methods} (without $1/2$),
the sublattice magnetization and staggered order parameter are
\begin{equation}
 m_l = n_{l\uparrow} - n_{l\downarrow},
 \qquad
 m_{\mathrm{AF}} = \frac{m_A - m_B}{2}.
 \label{eq:app-af-order-param}
\end{equation}

\begin{table*}[tbp]
  \caption{Summary of zero-field two-sublattice real-frequency spin-GW
  calculations at $L=24$, $U=4$, $\mu=2$, $t'=0$, and $\alpha=0$,
  together with independent $\eta=0$ Matsubara benchmarks
  ($N_\tau=1024$). Here $m_{\mathrm{AF}}$ is defined in
  Eq.~\eqref{eq:app-af-order-param} and $n$ is the site density.
  The splittings $\Delta_X$ and $\Delta_N$ denote the peak-to-peak
  separation of the symmetrized spectrum $A(\mathbf k,\omega)$ at
  $\mathbf k=(\pi,0)$ and $(\pi/2,\pi/2)$. The error $\varepsilon_G$ is the
  combined relative $L^2$ error of Eq.~\eqref{eq:spectral-projection}
  against the independent symmetrized Matsubara Green's function over the
  first 16 positive fermionic Matsubara frequencies at both momenta.
  Rows marked $\eta\to 0$ give the three-point quadratic extrapolation,
  compared with $m_{\mathrm{AF}}^{\mathrm{Mat}}$ ($0.596202$, $0.597431$,
  and $0.597459$ at $\beta=8,12,16$).}
  \label{tab:af-benchmark}
  \begin{ruledtabular}
  \begin{tabular}{cccccccc}
    $\beta$ & $\eta$ & $N_\omega$ & $m_{\mathrm{AF}}$ & $|1-n|$ & $\Delta_X$ & $\Delta_N$ & $\varepsilon_G$ \\
    \hline
    8  & $0.01$      & 24576 & 0.588948 & $9.1\times 10^{-8}$ & 1.7448 & 1.7240 & $1.95\times 10^{-2}$ \\
    8  & $0.005$     & 49152 & 0.592609 & $2.0\times 10^{-8}$ & 1.7630 & 1.7370 & $9.65\times 10^{-3}$ \\
    8  & $0.0025$    & 98304 & 0.594414 & $1.1\times 10^{-8}$ & 1.7721 & 1.7487 & $4.80\times 10^{-3}$ \\
    8  & $\eta\to 0$ & ---   & 0.596201 & ---                 & ---    & ---    & $1.79\times 10^{-6}$ \\
    \hline
    12 & $0.01$      & 24576 & 0.590711 & $5.4\times 10^{-7}$ & 1.7448 & 1.7240 & $1.78\times 10^{-2}$ \\
    12 & $0.005$     & 49152 & 0.594098 & $3.4\times 10^{-7}$ & 1.7682 & 1.7474 & $8.80\times 10^{-3}$ \\
    12 & $0.0025$    & 98304 & 0.595774 & $4.4\times 10^{-7}$ & 1.7773 & 1.7539 & $4.37\times 10^{-3}$ \\
    12 & $\eta\to 0$ & ---   & 0.597439 & ---                 & ---    & ---    & $2.01\times 10^{-5}$ \\
    \hline
    16 & $0.01$      & 24576 & 0.590813 & $9.0\times 10^{-7}$ & 1.7448 & 1.7240 & $1.77\times 10^{-2}$ \\
    16 & $0.005$     & 49152 & 0.594175 & $8.8\times 10^{-8}$ & 1.7682 & 1.7474 & $8.76\times 10^{-3}$ \\
    16 & $0.0025$    & 98304 & 0.595831 & $6.4\times 10^{-7}$ & 1.7773 & 1.7539 & $4.35\times 10^{-3}$ \\
    16 & $\eta\to 0$ & ---   & 0.597471 & ---                 & ---    & ---    & $4.01\times 10^{-5}$ \\
  \end{tabular}
  \end{ruledtabular}
\end{table*}

Before restoring $\mathrm{SU}(2)$ symmetry, we solve the real-frequency
GGW equations~\eqref{eq:ggw-frequency-branch-closure}--\eqref{eq:ggw-free-input}
on the $A$--$B$ lattice. The broken-symmetry propagator
$G^{ll'}_{\alpha_1\alpha_2}$ lives in sublattice--spin space, while
$P^{al,bl'}$ and $W^{al,bl'}$ live in sublattice--channel space
($\alpha_1,\alpha_2\in\{\uparrow,\downarrow\}$, $a,b\in\{x,y,z\}$). In
all calculations, the external staggered Zeeman field is set to zero so
that the self-consistent iteration converges to a zero-field
broken-symmetry AF solution.

To restore continuous $\mathrm{SU}(2)$ spin-rotation symmetry on the
real-frequency axis, we average the broken-symmetry retarded Green's
function over all global rotations $U\in\mathrm{SU}(2)$ following
Ref.~\cite{Xiao2026}. Using the normalized Haar integral
$\int dU\,[U^*]_{\alpha_1}^{\alpha_1'}U_{\alpha_2}^{\alpha_2'}
=\frac{1}{2}\delta_{\alpha_1'\alpha_2'}\delta_{\alpha_1\alpha_2}$, the
symmetrized real-frequency propagator is
\begin{align}
 \bar G_{\alpha_1\alpha_2}^R(\mathbf x_1,\mathbf x_2;\omega)
 &=\int dU\,[U^*]_{\alpha_1}^{\alpha_1'}U_{\alpha_2}^{\alpha_2'}
   G_{\alpha_1'\alpha_2'}^R(\mathbf x_1,\mathbf x_2;\omega)
 \notag\\
 &=\frac{1}{2}\delta_{\alpha_1\alpha_2}\bigl[
   G_{\uparrow\uparrow}^R+G_{\downarrow\downarrow}^R
 \bigr](\mathbf x_1,\mathbf x_2;\omega).
 \label{eq:app-af-su2-avg}
\end{align}
A collinear $z$-polarized N\'eel state is invariant under a $\pi$ spin
rotation about the $x$ axis combined with a nearest-neighbor shift
$\mathbf a_x$. Thus the broken-symmetry propagator obeys
$G_{\alpha_1\alpha_2}^R(\mathbf x_1,\mathbf x_2;\omega)
=G_{\bar\alpha_1\bar\alpha_2}^R(\mathbf x_1+\mathbf a_x,\mathbf x_2+\mathbf a_x;\omega)$
($\bar\uparrow=\downarrow$, $\bar\downarrow=\uparrow$). Inserting this
relation into Eq.~\eqref{eq:app-af-su2-avg} gives
\begin{equation}
 \bar G_{\alpha_1\alpha_2}^R(\mathbf x_1,\mathbf x_2;\omega)
 =\bar G_{\alpha_1\alpha_2}^R(\mathbf x_1+\mathbf a_x,\mathbf x_2+\mathbf a_x;\omega),
 \label{eq:app-af-trans}
\end{equation}
so $\mathrm{SU}(2)$ symmetrization automatically restores full
square-lattice translational invariance~\cite{Xiao2026}.

Therefore, $\bar G^R$ has a Fourier transform over the full original
Brillouin zone $B=B_{AB}\cup\{\mathbf k+\mathbf Q\mid\mathbf k\in B_{AB}\}$.
Define the $A$--$B$ reciprocal-space symmetrized blocks in the
intracell gauge ($\mathbf u_A=\mathbf 0$, $\mathbf u_B=\mathbf a_x$) as
$\tilde{\bar G}^{ll',R}(\mathbf k,\omega)
=\frac{1}{2}\sigma^0\bigl[\tilde G^{ll',R}_{\uparrow\uparrow}(\mathbf k,\omega)
+\tilde G^{ll',R}_{\downarrow\downarrow}(\mathbf k,\omega)\bigr]$.
Unfolding onto $B$ gives, for $\mathbf k\in B_{AB}$ (using
$\mathbf Q\cdot\mathbf a_x=\pi$),
\begin{align}
 \tilde{\bar G}^R(\mathbf k,\omega)
 &=\frac{1}{2}\Bigl[
   \tilde{\bar G}^{AA,R}+\tilde{\bar G}^{BB,R}
 \notag\\
 &\quad{}+e^{i\mathbf k\cdot\mathbf a_x}\tilde{\bar G}^{AB,R}
   +e^{-i\mathbf k\cdot\mathbf a_x}\tilde{\bar G}^{BA,R}
 \Bigr],
 \notag\\
 \tilde{\bar G}^R(\mathbf k+\mathbf Q,\omega)
 &=\frac{1}{2}\Bigl[
   \tilde{\bar G}^{AA,R}+\tilde{\bar G}^{BB,R}
 \notag\\
 &\quad{}-e^{i\mathbf k\cdot\mathbf a_x}\tilde{\bar G}^{AB,R}
   -e^{-i\mathbf k\cdot\mathbf a_x}\tilde{\bar G}^{BA,R}
 \Bigr],
 \label{eq:app-af-unfold}
\end{align}
where all sublattice blocks on the right-hand side are evaluated at
$(\mathbf k,\omega)$~\cite{Xiao2026}. The symmetrized real-frequency
spectral function (per spin, normalized to
$\int_{-\infty}^{\infty}A(\mathbf k,\omega)\,d\omega=1$) is
\begin{equation}
 A(\mathbf k,\omega)
 =-\frac{1}{2\pi}\mathrm{Im}\,\operatorname{tr}_s\!\bigl[\tilde{\bar G}^R(\mathbf k,\omega)\bigr].
 \label{eq:app-af-spectral}
\end{equation}

\subsection{Antinodal and nodal symmetrized spectra, convergence, and Matsubara benchmark}
\label{app:af-results}

All real-frequency AF solutions are converged on $\omega\in[-64,64]$
with frequency grids scaled inversely with $\eta$
(Table~\ref{tab:af-benchmark}). Every run preserves half filling
($|n-1|<10^{-6}$) and the spectral sum rule.

Figure~\ref{fig:af-spectra} shows the symmetrized spectra
$A(\mathbf k,\omega)$ at the antinode $\mathbf k=(\pi,0)$ and node
$\mathbf k=(\pi/2,\pi/2)$. At both momenta, AF correlations open a
particle-hole-symmetric gap between two sharp coherent peaks at
$\pm\omega_p$ that carry most of the spectral weight. Here the peak-to-peak
splitting $\Delta_{X,N}$ in Table~\ref{tab:af-benchmark} denotes the
distance between the positive- and negative-frequency peak maxima
rather than a strict gap edge.

This momentum dependence goes beyond static mean-field theory. For
$t'=0$, both $(\pi,0)$ and $(\pi/2,\pi/2)$ satisfy
$\varepsilon_{\mathbf k}=0$, so static Hartree--Fock theory would place
degenerate peaks at $\pm Um_{\mathrm{AF}}/2$. In spin-GW, dynamical
correlations in the self-energy $\Sigma_{\mathrm c}$ strongly reduce
the effective splitting below this static
value~\cite{Xiao2026,Schafer2021}. Moreover, the momentum
dependence of $\Sigma_{\mathrm c}$ lifts the static degeneracy and
consistently gives a larger peak splitting at the antinode than at the
node across all $\eta$ and $\beta$ [Figs.~\ref{fig:af-spectra}(b),(e),
Table~\ref{tab:af-benchmark}].

As $\eta$ is halved from $0.01$ to $0.005$ and $0.0025$ at $\beta=12$,
the residual spectral floor inside the gap drops steadily
[Figs.~\ref{fig:af-spectra}(a),(d)], showing that it comes from
finite-$\eta$ Lorentzian tails. At the same time, the coherent peaks sharpen smoothly and shift slightly
outward as $m_{\mathrm{AF}}$ approaches its $\eta\to 0$ limit
[Figs.~\ref{fig:af-spectra}(b),(e)]. Comparing temperatures at $\eta=0.0025$
[Figs.~\ref{fig:af-spectra}(c),(f)], thermal scattering at $\beta=8$
still broadens the peaks, whereas cooling to $\beta=12$ and $16$
suppresses in-gap scattering and saturates both $m_{\mathrm{AF}}$ and
the peak positions.

Finally, Table~\ref{tab:af-benchmark} compares the symmetrized
real-frequency results with independent $\eta=0$ Matsubara spin-GW
calculations. Projecting $A(\mathbf k,\omega)$ onto the first 16
positive Matsubara frequencies via Eq.~\eqref{eq:spectral-projection}
and applying three-point quadratic $\eta\to 0$ extrapolation reduces the
combined relative $L^2$ error to $10^{-6}\text{--}10^{-5}$, while
$m_{\mathrm{AF}}^{\eta\to 0}$ matches the Matsubara value to five digits
at all three temperatures.

\bibliography{references}

\end{document}